\documentclass[11pt,letterpaper]{article}
\usepackage[margin=1in]{geometry}
\usepackage[T1]{fontenc}
\usepackage{lmodern,microtype,amsmath,amssymb,booktabs,array,graphicx,float}
\usepackage[dvipsnames]{xcolor}
\usepackage[authoryear,round]{natbib}
\usepackage{fancyhdr,caption,tikz,pgfplots}
\usepackage[colorlinks=true,linkcolor=MidnightBlue,citecolor=MidnightBlue,urlcolor=MidnightBlue]{hyperref}
\usetikzlibrary{patterns,arrows.meta}
\usepgfplotslibrary{groupplots}
\pgfplotsset{compat=1.18}
\definecolor{navy}{HTML}{245577}\definecolor{slate}{HTML}{495D71}
\definecolor{tealblue}{HTML}{007F79}\definecolor{burnt}{HTML}{AC502B}
\pgfplotsset{paper/.style={scale only axis, axis x line*=bottom, axis y line*=left,
  y axis line style={draw=none}, ytick style={draw=none},
  x axis line style={draw=gray!60, line width=.4pt}, xtick style={draw=gray!60, line width=.4pt},
  xtick align=outside, major tick length=2pt, ymajorgrids, grid style={draw=gray!25, line width=.3pt},
  tick label style={font=\scriptsize}, label style={font=\scriptsize},
  title style={at={(0,1)}, anchor=south west, inner xsep=0pt, inner ysep=2.5pt, font=\small\bfseries},
  legend style={draw=none, fill=white, fill opacity=.85, text opacity=1, font=\scriptsize,
    legend cell align=left, inner sep=1.5pt},
  every axis plot/.append style={line join=round}, scaled y ticks=false,
  yticklabel style={/pgf/number format/fixed}}}
\renewcommand{\arraystretch}{1.13}
\newcommand{\note}[1]{\par\vspace{3pt}{\footnotesize\raggedright #1\par}}
\expandafter\def\expandafter\UrlBreaks\expandafter{\UrlBreaks\do\-\do\_}
\hypersetup{pdftitle={The Cost of Waiting: When Mean Reversion Fails to Pay},pdfauthor={Ajay Kumar Verma, Shravya Barkam},bookmarksnumbered,bookmarksdepth=3,bookmarksopen,bookmarksopenlevel=1}
\title{\vspace{-1.35cm}\textbf{The Cost of Waiting}\\[4pt]\Large\textbf{When Mean Reversion Fails to Pay}\\[6pt]\large What Investors Capture after Execution and Costs}
\author{Ajay Kumar Verma\thanks{\scriptsize Independent Researchers. Emails (in author order)\enspace
\textcolor{MidnightBlue}{azay.verma@gmail.com}, \textcolor{MidnightBlue}{shravya.barkam@gmail.com}.}
\and Shravya Barkam\footnotemark[1]}
\date{December 2026}
\usepackage{placeins}

\begin{document}
\maketitle
\begin{abstract}
A pairs trade buys one of two similar assets when it appears undervalued and sells the other. It earns a profit if the gap between their prices closes, a movement known as mean reversion. This paper examines how much of such a recovery an investor can retain after delayed execution and trading costs. We apply one trading rule to more than one hundred pairs of exchange-traded funds and cryptocurrencies between 2008 and 2026. Some prices do recover, but investors receive only a small part of the recovery. Where the recovery was larger than chance can explain, prices covered 87\% of the original gap on average, whereas positions that were opened and closed one day after the trading signals captured only 11\% of it. Most of the movement took place before a position could be opened or was lost before it could be closed, and even low trading costs eliminated the remaining gain. Recoveries beyond chance occurred only where the price gaps, and with them the potential profits, were small. A high share of profitable trades proved to be weak evidence of a recovery, because random price movements led to a similar share. Longer holding periods did not improve the average result, and market stress indicated larger temporary losses without a reliably higher return. We conclude that a recovery in historical prices is not sufficient evidence of a profit for the investor. The findings are exploratory and suggest four tests for strategies that rely on mean reversion. The tests examine the economic reason for convergence, the evidence of a recovery, the part that an investor can capture and the profit that remains after costs.
\end{abstract}

\clearpage
\phantomsection\pdfbookmark[1]{Summary for practitioners}{summary}\label{app:summary}
{\large\bfseries Summary for practitioners\par}\vspace{4pt}
Pairs trading relies on mean reversion, the tendency of a price gap between two similar assets to close. This study examines how much of such a recovery an investor can retain after delayed execution and trading costs. One trading rule was applied to 94 pairs of exchange-traded funds and nine pairs of cryptocurrencies. It led to 6,250 closed trades between 2008 and 2026.

\vspace{5pt}
{\renewcommand{\arraystretch}{1}\setlength{\tabcolsep}{0pt}
\begin{tabular}{@{}>{\raggedright\arraybackslash}p{0.31\textwidth}@{\hspace{0.035\textwidth}}>{\raggedright\arraybackslash}p{0.31\textwidth}@{\hspace{0.035\textwidth}}>{\raggedright\arraybackslash}p{0.31\textwidth}@{}}
\textbf{\color{navy}1. Profits are weak evidence of a recovery} & \textbf{\color{navy}2. Investors receive a small part of the recovery} & \textbf{\color{navy}3. Even low costs eliminate the gain}\\[1pt]
\footnotesize Eleven pairs of U.S. equity funds: \textcolor{tealblue}{\textbf{actual trades}} and simulated random movements & \footnotesize Seventeen pairs with a recovery larger than chance can explain: share of the original gap & \footnotesize The same seventeen pairs: \textcolor{tealblue}{\textbf{number of pairs with a profit}} at different trading costs\\[2pt]
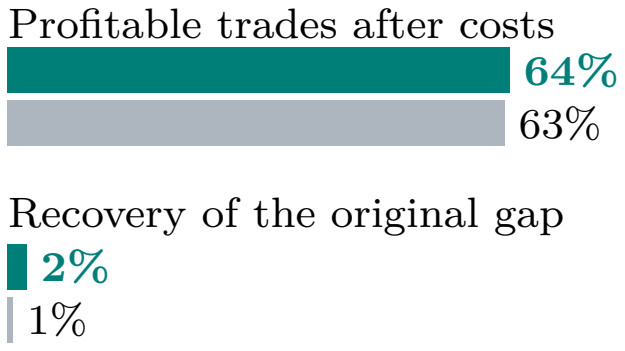
\begin{tikzpicture}[baseline=(current bounding box.north), x=0.0520cm, y=1cm]
\path (0,0.42) (96.15,-2.18);
\node[font=\scriptsize, anchor=south west, inner xsep=0pt, inner ysep=1.5pt] at (0,-0.00) {Profitable trades after costs};
\fill[tealblue] (0,-0.00) rectangle (63.91,-0.30);
\fill[slate!45] (0,-0.35) rectangle (63.28,-0.65);
\node[font=\scriptsize\bfseries, text=tealblue, anchor=west, inner sep=2.5pt] at (63.91,-0.15) {64\%};
\node[font=\scriptsize, anchor=west, inner sep=2.5pt] at (63.28,-0.50) {63\%};
\node[font=\scriptsize, anchor=south west, inner xsep=0pt, inner ysep=1.5pt] at (0,-1.30) {Recovery of the original gap};
\fill[tealblue] (0,-1.30) rectangle (2.47,-1.60);
\fill[slate!45] (0,-1.65) rectangle (0.75,-1.95);
\node[font=\scriptsize\bfseries, text=tealblue, anchor=west, inner sep=2.5pt] at (2.47,-1.45) {2\%};
\node[font=\scriptsize, anchor=west, inner sep=2.5pt] at (0.75,-1.80) {1\%};
\end{tikzpicture} &
\begin{tikzpicture}[baseline=(current bounding box.north), x=1.27cm, y=0.0195cm]
\draw[gray!70, line width=.5pt] (-0.5,0) -- (3.5,0);
\fill[tealblue] (-0.42,0.00) rectangle (0.42,86.66);
\fill[burnt!75] (0.58,40.72) rectangle (1.42,86.66);
\fill[burnt!75] (1.58,10.94) rectangle (2.42,40.72);
\fill[navy] (2.58,0.00) rectangle (3.42,10.94);
\draw[gray!75, line width=.4pt] (0.42,86.66) -- (0.58,86.66);
\draw[gray!75, line width=.4pt] (1.42,40.72) -- (1.58,40.72);
\draw[gray!75, line width=.4pt] (2.42,10.94) -- (2.58,10.94);
\node[font=\scriptsize\bfseries, anchor=south, inner sep=2pt] at (0,86.66) {87\%};
\node[font=\scriptsize\bfseries, anchor=south, inner sep=2pt] at (1,86.66) {$-46$};
\node[font=\scriptsize\bfseries, anchor=south, inner sep=2pt] at (2,40.72) {$-30$};
\node[font=\scriptsize\bfseries, anchor=south, inner sep=2pt] at (3,10.94) {11\%};
\node[font=\scriptsize, anchor=north, align=center, inner sep=2.5pt] at (0,0) {observed};
\node[font=\scriptsize, anchor=north, align=center, inner sep=2.5pt] at (1,0) {before\\opening};
\node[font=\scriptsize, anchor=north, align=center, inner sep=2.5pt] at (2,0) {after\\exit};
\node[font=\scriptsize, anchor=north, align=center, inner sep=2.5pt] at (3,0) {captured};
\end{tikzpicture} &
\begin{tikzpicture}[baseline=(current bounding box.north), x=0.82cm, y=0.1cm]
\path (-0.5,20) (5.5,-9.5);
\draw[gray!70, line width=.5pt] (-0.5,0) -- (5.5,0);
\fill[tealblue] (-0.33,0) rectangle (0.33,16); \node[font=\scriptsize\bfseries, anchor=south, inner sep=2pt] at (0,16) {16}; \node[font=\scriptsize, anchor=north, inner sep=2.5pt] at (0,0) {0};
\fill[tealblue] (0.67,0) rectangle (1.33,6); \node[font=\scriptsize\bfseries, anchor=south, inner sep=2pt] at (1,6) {6}; \node[font=\scriptsize, anchor=north, inner sep=2.5pt] at (1,0) {1};
\fill[tealblue] (1.67,0) rectangle (2.33,3); \node[font=\scriptsize\bfseries, anchor=south, inner sep=2pt] at (2,3) {3}; \node[font=\scriptsize, anchor=north, inner sep=2.5pt] at (2,0) {2};
\fill[tealblue] (2.67,0) rectangle (3.33,1); \node[font=\scriptsize\bfseries, anchor=south, inner sep=2pt] at (3,1) {1}; \node[font=\scriptsize, anchor=north, inner sep=2.5pt] at (3,0) {5};
\fill[tealblue] (3.67,0) rectangle (4.33,0.15); \node[font=\scriptsize\bfseries, anchor=south, inner sep=2pt] at (4,0) {0}; \node[font=\scriptsize, anchor=north, inner sep=2.5pt] at (4,0) {10};
\fill[tealblue] (4.67,0) rectangle (5.33,0.15); \node[font=\scriptsize\bfseries, anchor=south, inner sep=2pt] at (5,0) {0}; \node[font=\scriptsize, anchor=north, inner sep=2.5pt] at (5,0) {20};
\node[font=\scriptsize, anchor=north, inner sep=0pt] at (2.5,-4.6) {basis points for every dollar traded};
\end{tikzpicture}\\[3pt]
\footnotesize The rule closes a trade when the gap meets its moving average, even if prices have not recovered. & \footnotesize The average trade would have gained 13.6 basis points at the prices of the signals. One day later it gained 2.7, before costs of 20. & \footnotesize By chance alone, about three pairs would recover to this extent, and one to three of them would earn a profit, depending on the cost.\\
\end{tabular}

\vspace{7pt}
\begin{tabular}{@{}p{0.525\textwidth}@{\hspace{0.025\textwidth}}p{0.45\textwidth}@{}}
\textbf{\color{navy}Recovery by type of fund} & \textbf{\color{navy}Four tests for a mean-reversion strategy}\\[2pt]
\vspace{-15pt}{\footnotesize\setlength{\tabcolsep}{2.6pt}\renewcommand{\arraystretch}{0.95}\begin{tabular}[t]{@{}lrrrr@{}}\toprule
Recovery (\%) & \multicolumn{2}{c}{Broad pairs} & \multicolumn{2}{c}{Close pairs}\\\cmidrule(lr){2-3}\cmidrule(l){4-5}
& {\scriptsize observed} & {\scriptsize captured} & {\scriptsize observed} & {\scriptsize captured}\\\midrule
U.S. equities & 2 & $-1$ & 53 & 5\\
Bonds & $-7$ & $-14$ & 53 & $-2$\\
Commodities & $-4$ & $-6$ & 52 & $-8$\\
Currencies & 19 & 14 & 68 & 9\\
Crypto funds & 9 & 8 & $-101$ & $-201$\\
\enspace without GBTC--IBIT &  &  & 93 & $-12$\\
Bitcoin and other coins & 12 & 12 &  & \\
Real estate & $-11$ & $-10$ & 28 & $-5$\\
Themes &  &  & 1 & $-8$\\
\bottomrule\end{tabular}} & \vspace{-9pt}\footnotesize \begin{list}{\textbf{\arabic{enumi}.}}{\usecounter{enumi}\leftmargin=1.35em\labelwidth=1.0em\labelsep=0.35em\topsep=0pt\itemsep=1.6pt\parsep=0pt\partopsep=0pt}\raggedright
\item \emph{Economic relationship.} Identify what would bring the two prices together. A common sector or theme was not sufficient.
\item \emph{Statistical recovery.} Compare the average recovery of the closed trades with the range of chance, which has to be simulated for each pair.
\item \emph{Executable recovery.} Repeat the calculation with the prices at which the position was opened and closed.
\item \emph{Economic profit.} Subtract the costs of the investor who intends to trade.
\end{list}\\
\end{tabular}

\vspace{5pt}
\textbf{\color{navy}Holding period and risk}\par\vspace{2pt}
{\footnotesize \begin{list}{\textbullet}{\usecounter{enumi}\leftmargin=1.35em\labelwidth=1.0em\labelsep=0.35em\topsep=0pt\itemsep=1.6pt\parsep=0pt\partopsep=0pt}\raggedright
\item \emph{A longer holding period did not improve the average result.} Of the 28\% of positions that were open after 40 trading days, 63\% improved until their exit, but the average change was only 0.12\% (95\% interval $-0.50$\% to 0.45\%).
\item \emph{Market stress increased temporary losses.} In the eleven equity pairs, losses within 20 trading days were about one third larger under stress ($p=0.04$, and $p=0.10$ without losses after the closing of the gap). Between similar funds the observed recovery rose from 26\% to 41\%, but the captured recovery was only $-6$\% and 0\%.
\item \emph{Recent volatility indicated risk, but it did not identify profitable trades.} A position size that follows the recent volatility of the gap reduced the worst losses over 20 trading days by more than a constant smaller size did. However, the maximum drawdown was larger and the return per unit of risk was lower.
\end{list}
}}

\vspace{5pt}{\footnotesize Broad pairs combine a broad fund with one of its parts, and close pairs two funds for the same market segment. The observed recovery is measured between the two signals, and the captured recovery between the opening and the closing of the position, one day after the signals. One basis point is 0.01\%. The findings are exploratory, because the recovery ratio and most pairs were added after the first results were known. All returns are hypothetical. This is not investment advice.\par}

\clearpage
\section{Introduction}\label{sec:intro}
Pairs trading is an investment strategy that compares the prices of two similar assets. When the gap between these prices is unusually wide, an investor buys the asset that appears undervalued and sells the other. The position earns a profit if the gap narrows afterwards. The strategy relies on \emph{mean reversion}, the tendency of a price gap to return to its usual level.

Historical prices may show that such gaps closed, but this evidence does not establish that an investor would have earned a profit. The investor receives only the part of the movement that takes place between the opening and the closing of the position, and this part has to exceed the cost of trading. While the position is open, it can also show a loss, and the capital is not available for other investments. We summarize these burdens under the term \emph{cost of waiting}. This paper examines how much of a recovery an investor can retain after delayed execution and trading costs.

\begin{figure}[!htb]\centering
\begin{tikzpicture}
\begin{axis}[paper, width=14.6cm, height=6.0cm, xmin=-60, xmax=100, ymin=-3.4, ymax=21, xtick={-60,-40,-20,0,20,40,60,80,100}, ytick={0,5,10,15,20}, xlabel={Trading days since the signal}, ylabel={Distance from the original average (\%)}, clip=false]
\fill[burnt!7] (axis cs:0,-3.4) rectangle (axis cs:51,21);
\draw[black!75, line width=.8pt] (axis cs:-60,0) -- (axis cs:100,0);
\addplot[burnt, line width=1.4pt, densely dashed] coordinates {(-60,-0.08) (-59,-0.11) (-58,-0.14) (-57,-0.18) (-56,-0.22) (-55,-0.27) (-54,-0.30) (-53,-0.34) (-52,-0.36) (-51,-0.38) (-50,-0.43) (-49,-0.46) (-48,-0.47) (-47,-0.47) (-46,-0.47) (-45,-0.45) (-44,-0.43) (-43,-0.42) (-42,-0.41) (-41,-0.39) (-40,-0.38) (-39,-0.34) (-38,-0.32) (-37,-0.31) (-36,-0.30) (-35,-0.30) (-34,-0.31) (-33,-0.31) (-32,-0.31) (-31,-0.31) (-30,-0.30) (-29,-0.30) (-28,-0.30) (-27,-0.30) (-26,-0.31) (-25,-0.31) (-24,-0.32) (-23,-0.31) (-22,-0.31) (-21,-0.30) (-20,-0.29) (-19,-0.28) (-18,-0.27) (-17,-0.26) (-16,-0.24) (-15,-0.23) (-14,-0.21) (-13,-0.20) (-12,-0.17) (-11,-0.16) (-10,-0.14) (-9,-0.14) (-8,-0.14) (-7,-0.11) (-6,-0.10) (-5,-0.09) (-4,-0.06) (-3,-0.06) (-2,-0.06) (-1,-0.04) (0,0.00) (1,0.04) (2,0.08) (3,0.17) (4,0.24) (5,0.31) (6,0.44) (7,0.63) (8,0.78) (9,0.91) (10,1.08) (11,1.29) (12,1.53) (13,1.84) (14,2.01) (15,2.18) (16,2.35) (17,2.58) (18,2.79) (19,2.97) (20,3.16) (21,3.37) (22,3.58) (23,3.75) (24,3.98) (25,4.22) (26,4.43) (27,4.69) (28,4.92) (29,5.14) (30,5.33) (31,5.52) (32,5.74) (33,5.93) (34,6.16) (35,6.39) (36,6.64) (37,6.83) (38,7.04) (39,7.27) (40,7.49) (41,7.75) (42,8.02) (43,8.23) (44,8.46) (45,8.67) (46,8.87) (47,9.05) (48,9.23) (49,9.42) (50,9.61) (51,9.82) (52,9.96) (53,10.13) (54,10.30) (55,10.46) (56,10.58) (57,10.71) (58,10.84) (59,10.92) (60,11.00) (61,11.04) (62,11.07) (63,11.10) (64,11.13) (65,11.17) (66,11.15) (67,11.07) (68,11.00) (69,10.95) (70,10.87) (71,10.73) (72,10.52) (73,10.25) (74,10.09) (75,9.92) (76,9.76) (77,9.56) (78,9.40) (79,9.23) (80,9.01) (81,8.75) (82,8.50) (83,8.36) (84,8.17) (85,7.97) (86,7.80) (87,7.56) (88,7.38) (89,7.25) (90,7.12) (91,6.99) (92,6.83) (93,6.68) (94,6.54) (95,6.38) (96,6.23) (97,6.13) (98,5.98) (99,5.81) (100,5.67)};
\addplot[navy, line width=1.3pt] coordinates {(-60,0.06) (-59,-0.43) (-58,-1.20) (-57,-1.24) (-56,-1.53) (-55,-1.29) (-54,-2.20) (-53,-1.11) (-52,-1.09) (-51,-2.25) (-50,-1.63) (-49,0.35) (-48,0.77) (-47,1.21) (-46,1.97) (-45,2.56) (-44,1.63) (-43,1.58) (-42,1.97) (-41,1.67) (-40,2.82) (-39,2.17) (-38,1.65) (-37,1.62) (-36,1.23) (-35,0.86) (-34,0.72) (-33,0.97) (-32,0.60) (-31,0.98) (-30,0.22) (-29,-0.08) (-28,0.09) (-27,-0.59) (-26,-0.92) (-25,-0.89) (-24,-0.25) (-23,-0.50) (-22,-0.31) (-21,-0.64) (-20,-0.52) (-19,-0.60) (-18,-0.91) (-17,-0.69) (-16,-0.79) (-15,-0.80) (-14,-0.97) (-13,-0.60) (-12,-1.04) (-11,-0.62) (-10,-1.23) (-9,-0.92) (-8,-0.18) (-7,-0.80) (-6,-0.07) (-5,0.37) (-4,-0.51) (-3,-0.55) (-2,0.57) (-1,1.32) (0,2.53) (1,2.11) (2,3.72) (3,3.00) (4,3.00) (5,6.56) (6,9.23) (7,7.82) (8,6.67) (9,8.11) (10,10.95) (11,14.68) (12,19.37) (13,11.42) (14,11.91) (15,12.94) (16,15.24) (17,14.03) (18,13.16) (19,12.83) (20,15.30) (21,15.25) (22,11.67) (23,15.02) (24,16.02) (25,13.52) (26,16.24) (27,14.91) (28,13.54) (29,12.13) (30,11.68) (31,13.37) (32,11.65) (33,12.70) (34,13.36) (35,14.06) (36,11.36) (37,11.86) (38,13.37) (39,12.73) (40,14.81) (41,15.81) (42,11.92) (43,12.84) (44,11.79) (45,10.96) (46,10.15) (47,10.43) (48,10.23) (49,10.52) (50,11.60) (51,7.38) (52,10.16) (53,9.40) (54,9.04) (55,7.70) (56,7.36) (57,7.30) (58,5.41) (59,6.38) (60,4.91) (61,3.84) (62,5.11) (63,4.90) (64,5.67) (65,5.15) (66,4.78) (67,3.52) (68,3.62) (69,3.31) (70,2.37) (71,1.86) (72,3.20) (73,1.77) (74,2.14) (75,3.33) (76,3.19) (77,4.60) (78,2.50) (79,0.10) (80,-0.71) (81,0.21) (82,3.52) (83,3.62) (84,4.08) (85,3.18) (86,2.03) (87,4.14) (88,5.62) (89,4.37) (90,3.64) (91,3.69) (92,2.79) (93,4.70) (94,3.66) (95,5.13) (96,4.83) (97,3.27) (98,3.27) (99,4.28) (100,3.40)};
\draw[gray!75, densely dotted, line width=.7pt] (axis cs:0,-3.4) -- (axis cs:0,21);
\draw[gray!75, densely dotted, line width=.7pt] (axis cs:51,-3.4) -- (axis cs:51,21);
\addplot[only marks, mark=*, mark size=2.3pt, black!85] coordinates {(0,2.53) (51,7.38) (80,-0.71)};
\node[font=\scriptsize\bfseries, anchor=north, inner sep=2pt] at (axis cs:25.5,20.9) {position open};
\node[font=\scriptsize, anchor=east, align=right, inner sep=6pt] at (axis cs:-3,6.6) {\textbf{Signal}\\the gap is 2.5\%\\from its average}; \draw[gray!80, line width=.4pt] (axis cs:-6,5.0) -- (axis cs:-0.6,2.78);
\node[font=\scriptsize, anchor=west, align=left, inner sep=3pt] at (axis cs:55,17.0) {\textbf{Exit signal}\\the gap is 7.4\% from its original\\average, which it has not reached}; \draw[gray!80, line width=.4pt] (axis cs:57,14.6) -- (axis cs:51.5,7.73);
\node[font=\scriptsize, anchor=north west, align=left, inner sep=2pt] at (axis cs:82,-0.45) {\textbf{Recovery}\\day 80};
\node[font=\scriptsize, text=navy, anchor=west, inner sep=2pt] at (axis cs:20.5,17.4) {\textbf{price gap}};
\node[font=\scriptsize, text=burnt!90!black, anchor=west, inner sep=2pt] at (axis cs:76.5,11.2) {\textbf{moving average}};
\node[font=\scriptsize, anchor=north west, inner sep=2pt] at (axis cs:9,-0.2) {original average};
\end{axis}
\end{tikzpicture}
\caption{A trade that ended although the gap had not recovered: insurance companies (KIE) and the financial sector (XLF) from June 2008 to February 2009. The distance is measured in percent of the amount invested, with the hedge of the signal day. The signal occurred on September 24, 2008. The exit signal of December 5 ended the trade because the moving average had moved toward the gap. The position was opened and closed at the close of the following trading days. The gap returned to its original average on January 20, 2009.}\label{fig:trade}
\end{figure}
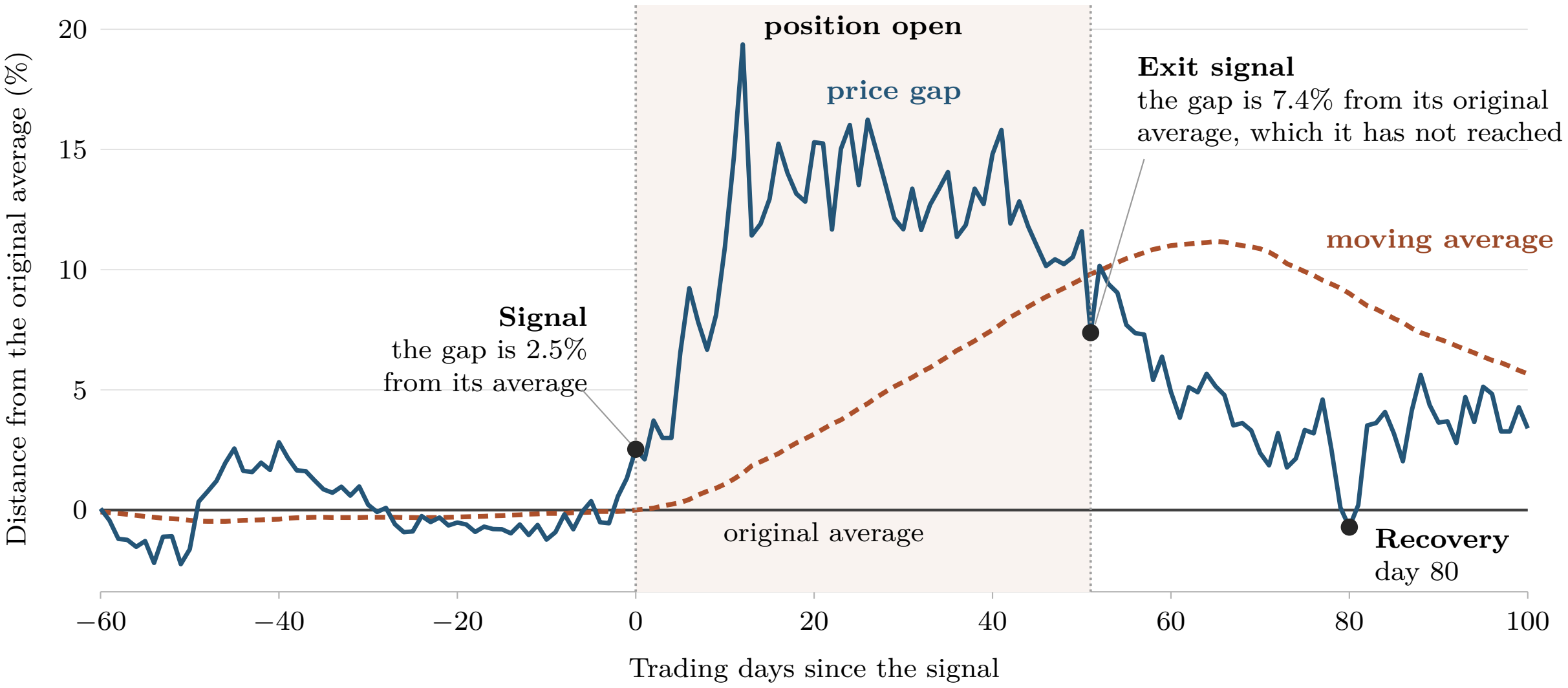

Figure~\ref{fig:trade} illustrates the problem with one trade. At the close of September 24, 2008, insurance companies appeared undervalued in comparison with the financial sector as a whole. A common trading rule gave a signal, and the position was opened at the close of the next day. The rule ends a trade when the gap meets its moving average, which is the average gap of the last 60 trading days and is calculated again every day. This condition was met on December 5, 51 trading days after the signal. On that day, however, the gap was almost three times as wide as on the day of the signal, so prices had not recovered. The trade ended because the moving average had gradually risen until it met the gap. The position was closed on the next trading day with a loss of 6.6\% after costs.

The example shows that the closing of a trade, the recovery of prices and the profit of an investor are three different events. We examine them with one trading rule and 103 pairs. Of these, 94 consist of exchange-traded funds for stocks, bonds, commodities, currencies, crypto-assets, real estate and investment themes, and nine combine Bitcoin with another cryptocurrency. Between July 2008 and December 2026 the rule produced 6,250 closed trades. For every trade we measure the share of the original gap that prices had covered when the trade ended. We compare this share with the result of random movements, which are simulated price movements of the same size whose direction is decided by chance. We then calculate which part of the recovery a position received and what remained after trading costs.

The analysis leads to three main findings.
\makeatletter\@beginparpenalty=10000\makeatother
\begin{enumerate}\setlength{\itemsep}{2pt}
\item \emph{A high share of profitable trades is weak evidence of a recovery.} In eleven pairs of a U.S. sector fund and an industry fund, 64\% of the closed trades earned a profit after costs. With random movements the share would have been 63\%. The exit rule explains this agreement, because it closes a trade when the gap meets its moving average, and the average itself moves toward the gap. Prices had covered only 2\% of the original gap on average, and the average trade lost 0.23\% of the amount invested, or \$23 for every \$10,000.
\item \emph{Some prices do recover, but investors receive only a small part of the recovery.} In seventeen pairs the recovery was larger than random movements can explain, whereas about three such pairs would be expected by chance alone. In the seventeen pairs, prices covered 87\% of the gap between the signal to open a position and the signal to close it. A position that was opened and closed one day after these signals received 11\%. Its average gain before costs was 2.7 basis points, where one basis point is one hundredth of a percent. At the prices of the signals, which no investor can obtain, the gain would have been 13.6 basis points.
\item \emph{Even low trading costs eliminate the remaining gain.} Without costs, sixteen of the seventeen pairs earned a profit on average. A cost of one basis point per dollar traded, which is one cent for every \$100, eliminates the profit in ten of them. At a cost of ten basis points no pair remains profitable. Another seventeen pairs did earn a profit at this cost, but their recovery did not exceed what chance can explain. Random movements would lead to about 22 profitable pairs, and eight of the seventeen consist of crypto-assets.
\end{enumerate}

\makeatletter\@beginparpenalty=-51\makeatother
Two further results concern the holding period and its risk. First, a longer holding period did not improve the average result. Of the positions that were still open after 40 trading days, 63\% improved until their exit signal, but the average change was only 0.12\%, with a 95\% interval from $-0.50$\% to 0.45\% (Section~\ref{sec:waiting}). Second, market stress, which was the original subject of the study, raised the temporary losses of the equity pairs by about one third. The strength of this evidence depends on how the losses are measured (Section~\ref{sec:stress}). We also examine a simple rule that reduces the size of a position when the gap has recently been volatile. The rule lowered the volatility of a portfolio and its worst losses over 20 trading days by more than a constant smaller size did. However, the largest decline of the portfolio was greater, and its return per unit of risk was lower.

The paper contributes a method for the evaluation of trading strategies. Its central measure is the \emph{recovery ratio}, the share of the original gap that prices have covered when a trade is closed. The ratio separates the movement of prices from that of the average that determines the exit. Random movements of the same size provide a benchmark for every exit rule, because they show the result that the rule would produce if prices had no tendency to recover. The \emph{captured recovery} repeats the measurement with the prices at which an investor can trade. Together with trading costs, these measures lead to four tests (Section~\ref{sec:implications}). The tests can be applied to any strategy that relies on mean reversion, and they identify the stage at which a strategy fails.

The study did not begin with this question. One pair of energy funds suggested hypotheses about market stress, and these hypotheses were tested with eleven pairs that follow from a fixed rule. The recovery ratio, the comparison with random movements, the comparison of trading costs and the other 92 pairs were added after these results were known. The three main findings are exploratory for this reason (Section~\ref{sec:measures}).

\section{Mean reversion and its limits}\label{sec:theory}
\subsection{Economic reasons for convergence}\label{sec:mechanism}
The gap between the prices of two similar assets can be written as the sum of two parts,
\begin{equation}
g_t=m_t+d_t,\label{eq:parts}
\end{equation}
where $m_t$ is a temporary mispricing that disappears over time and $d_t$ is a lasting change in the relative value of the two assets. An investor observes only the sum of the two parts. A position gains when the gap narrows after the position has been opened. It benefits from the part of the mispricing that is left at that time, and it is exposed to every later movement of $d_t$. The equation serves as economic intuition, and we do not estimate the two parts separately.

A gap closes reliably only if an economic mechanism brings the two prices together. When two funds hold the same assets, one of them can replace the other. Any difference between their prices gives investors a reason to buy the cheaper fund and to sell the more expensive one, and these trades remove the temporary part of the gap. Two assets that share only a sector, a theme or a commodity are not substitutes in this sense. News can change the value of one asset and leave that of the other unchanged, and the lasting part of the gap can then continue to grow.

The same reasoning limits the profit. Competition among investors with low costs should keep the gaps between close substitutes about as small as these costs. Wide gaps can persist only where substitution is difficult, and in these cases there is less reason to expect a recovery. As a result, a strategy that relies on mean reversion may face a choice between small gaps that close and wide gaps that may remain open. Section~\ref{sec:evidence} examines whether the data show this pattern.

Market stress, a period of unusually large price movements, can affect a gap in three ways. First, forced sales can move prices away from value for a short time, which increases the temporary part. Second, news can affect one asset more than the other, which increases the lasting part. Third, all movements can increase by a similar factor, which we call a change of scale. All three effects imply larger temporary losses, but only the first two change the direction of later movements. A comparison of losses alone cannot distinguish between them, and this paper measures losses and recovery separately for this reason.

\subsection{Related literature}
The theory of the limits of arbitrage explains why it is costly to wait for convergence. An investor who trades against a mispricing may first suffer losses and may be forced to sell when the opportunity is greatest \citep{limits}. \citet{liulongstaff} show that it is often optimal to hold less than the available collateral allows, even when convergence is certain.

Empirical research on pairs trading has concentrated on its profits. \citet{gatev} find that a simple rule for pairs of related stocks was profitable after estimated trading costs, although allowing for bid and ask prices and for costs reduced the profit. \citet{dofaff} report that such trading continues to perform strongly in prolonged market turbulence. Other studies examine why prices diverge. \citet{engelberg} find lower profits when the divergence follows news about the value of one company, and higher profits when it follows a temporary loss of liquidity. \citet{jacobsweber} identify the type of news, the attention of investors and the limits of arbitrage as important influences. \citet{cleggkrauss} model a gap as the sum of a random walk and a component that returns to its average, as in Equation~\eqref{eq:parts}.

The exit of a trade has received less attention. \citet{leeds} studies Bollinger bands, a rule that ends a trade when the price meets a moving average, and relates the return of a trade to its duration. The present paper measures directly how much of each closing is attributable to prices and how much to the moving average, and it compares the result with chance.

Evidence from other types of funds and markets is mixed. \citet{petajisto} shows that the prices of similar exchange-traded funds deviate from each other, above all for illiquid assets, and that strategies which used these deviations were profitable before transaction costs. \citet{zhangurquhart} find no significant profit of a pairs strategy in commodity futures. In the cryptocurrency markets examined by \citet{filkristoufek}, the most common method incurred losses with daily data. Research on other markets has also questioned the value of complex models. \citet{vermabond} find that a more complex network forecast a bond index less accurately than a simpler one. \citet{putri} report that continuous changes of volatility dominate the prices of short-term options, and that a model with two market states cannot represent them.

\section{Data and trading rule}\label{sec:method}
\subsection{Twelve pairs of equity funds}\label{sec:pairs}
An exchange-traded fund (ETF) holds a portfolio of assets, for example stocks, bonds, commodities or currencies, and its shares trade on an exchange in the same way as those of a company. State Street offers two families of stock funds that form natural pairs. Each Select Sector SPDR fund holds the companies of the S\&P 500 that belong to one sector, for example the financial sector. Each SPDR S\&P industry fund holds the companies of one industry, for example regional banks, including smaller firms \citep{ssga}. An industry and its sector respond to many of the same influences, so the prices of the two funds usually move together.

The study began with the energy sector fund (XLE) and the fund of oil and gas producers (XOP), which we call the \emph{original pair}. This pair suggested the hypotheses about stress and is not part of the 103 pairs. The eleven \emph{test pairs} follow from a rule that was written down before their prices were obtained. The rule combines every SPDR S\&P industry fund that traded on June 22, 2006, the first trading day of XOP, with the fund of its sector. No pair was removed after its results were known. Table~\ref{tab:pairs} in Appendix~\ref{app:details} lists all twelve pairs, and Table~\ref{tab:terms} explains the technical terms of the paper.

The test pairs do not provide eleven independent confirmations. They represent only six sectors, four of the eleven pairs contain financial funds, and all pairs passed through the crises of 2008 and 2020. The statistical tests take this dependence into account.

\subsection{Ninety-two additional pairs}\label{sec:types}
A finding for U.S. equities may not apply to other markets. After the results of the test pairs were known, we applied the same rule to 92 additional pairs (Table~\ref{tab:universe}). The sample contains two kinds of pairs. A \emph{broad pair} consists of a broad fund and a fund of the same sponsor for one of its parts, for example a broad commodity fund and an agriculture fund. The test pairs are of this kind. A \emph{close pair} consists of two funds of different sponsors for the same market segment, for example two funds of high-yield bonds. Because crypto funds have a short history, we also combine Bitcoin directly with the nine other coins that were the largest in January 2018 \citep{frankel}. These nine combinations are counted as broad pairs.

\begin{table}[!htb]\centering\footnotesize
\caption{Composition of the sample of 103 pairs}\label{tab:universe}
\setlength{\tabcolsep}{4.5pt}
\begin{tabular}{@{}lrlrlr@{}}\toprule
 & \multicolumn{2}{c}{Broad pairs: a fund and one of its parts} & \multicolumn{2}{c}{Close pairs: two funds, one segment} & Closed\\\cmidrule(lr){2-3}\cmidrule(lr){4-5}
Type & Pairs & Example & Pairs & Example & trades\\\midrule
U.S. equities & 11 & financial sector and regional banks & 8 & two funds for the S\&P 500 & 1,636\\
Bonds & 10 & bond market and corporate bonds & 12 & two high-yield bond funds & 1,831\\
Commodities & 5 & broad commodities and agriculture & 4 & two funds that store gold & 803\\
Currencies & 5 & six currencies and the euro & 1 & two U.S. dollar funds & 420\\
Crypto funds & 4 & large coins and Bitcoin & 4 & two Bitcoin funds & 110\\
Coins, traded directly & 9 & Bitcoin and Ether &  &  & 212\\
Real estate & 2 & U.S. and residential real estate & 3 & two U.S. real estate funds & 340\\
Themes &  &  & 25 & two robotics funds & 898\\
\midrule All pairs & 46 & & 57 & & 6,250\\\bottomrule
\end{tabular}
\note{The sample contains 94 pairs of funds and nine pairs of cryptocurrencies. The original pair is not included. The number of closed trades refers to July 2008 to December 2026.}
\end{table}

\phantomsection\label{sec:related}Nine close pairs were added first. Each of them consists of a State Street fund and an iShares fund. Three of the nine hold the same assets, namely the stocks of the S\&P 500, those of the S\&P MidCap 400 and gold. The list of the other 83 pairs and the rule for their selection were written down before any of their gaps or trades was calculated, and no pair was removed afterwards. Appendix~B, which is part of the complete edition of this paper, documents the selection and the results of every pair (Section~B.18).

The trading rule is the same for all pairs, but the treatment of the data differs in three respects. First, the two amounts of a bond hedge can be very unequal, so for the 83 pairs the interest on their difference is included. This decision was made after a first calculation. Second, a pair is not traded in a year if the trading volume of one of its funds had been very low before, because outdated closing prices can give the false impression of a recovery. Third, the spot crypto funds began in 2024, and their first hedge is estimated from six months of prices, compared with two years for all other pairs.

Daily closing prices from \citet{yahoo}, adjusted for splits and distributions, begin on June 22, 2006 and end on December 24, 2026. The first two years are used for estimation, and the evaluation begins in July 2008.

\subsection{The trading rule}\label{sec:gap}
The trading rule determines how much of each asset is held, when a gap is considered unusual, and when a position is opened and closed. Table~\ref{tab:rule} summarizes it.

The amounts held in the two assets are chosen so that their common movements offset each other, which is called a \emph{hedge}. Let $h$ be the slope in a regression of the daily return of the industry fund on that of the sector fund over the two preceding calendar years. The slope states by how many percent the industry fund changed on average when the sector fund changed by 1\%. Each dollar invested is divided into $h/(1+h)$ dollars of the sector fund and $1/(1+h)$ dollars of the industry fund, held on opposite sides. In the example of Figure~\ref{fig:trade} the slope was 0.70. Each \$100 was divided into \$58.90 of the insurance fund, which was bought, and \$41.10 of the sector fund, which was sold.

With the prices $P_{S,t}$ and $P_{I,t}$ of the two funds, the hedged gap and its score are
\begin{equation}
g_t=\frac{h\ln P_{S,t}-\ln P_{I,t}}{1+h},\qquad z_t=\frac{g_t-\bar g_t}{s_t},\label{eq:gap}
\end{equation}
where $\bar g_t$ and $s_t$ are the average and the standard deviation of the gap over the previous 60 trading days. The natural logarithm ($\ln$) expresses changes in prices as percentage changes. The standard deviation measures the typical size of the variation, and the score states how many standard deviations the gap lies from its average. In the other pairs the broad fund, or the fund that is named first, takes the place of the sector fund.

The gap is considered unusual when the score rises above 2 or falls below $-2$. The asset that appears undervalued is then bought and the other is sold at the next day's close. An exit signal occurs when the score returns to zero, which means that the gap has met its moving average. The position is closed at the next day's close.

\begin{table}[!htb]\centering\footnotesize
\caption{The trading rule}\label{tab:rule}
\begin{tabular}{@{}l>{\raggedright\arraybackslash}p{14.1cm}@{}}\toprule
Assets & Two assets of a pair (Table~\ref{tab:universe}), for example an industry fund and the fund of its sector\\
Hedge & Slope $h$ of the daily returns of the second asset on those of the first over the two preceding calendar years. Each dollar is divided into $h/(1+h)$ dollars of the first and $1/(1+h)$ dollars of the second, on opposite sides.\\
Signal & The score of the gap is above 2 or below $-2$ at the close. The average and the standard deviation in the score refer to the previous 60 trading days.\\
Entry & Buy the asset that appears undervalued and sell the other at the next day's close.\\
Exit & Close the position at the close after the day on which the gap meets its moving average.\\
Size & The whole account. Two variants are examined in Section~\ref{sec:sizing}. \emph{Stress signals:} no new trade when the sector is stressed, and the share $\min(1,\,\sigma_{\mathrm{calm}}/\sigma_{\mathrm{stressed}})$ of the account when the stock market is stressed, where $\sigma$ is the standard deviation of the daily movements of the gap on calm and on stressed days of the two preceding years. \emph{Volatility rule:} the share $\min(1,\,\sigma_{\mathrm{usual}}/\sigma_{20})$ of Equation~\eqref{eq:size}.\\
Costs & 10 basis points for every dollar bought or sold\\
Updates & The hedge and the stress models are estimated again each January. The strategies of Section~\ref{sec:sizing} close all positions at the end of the year.\\\bottomrule
\end{tabular}
\end{table}

The construction of the gap has a considerable influence on the results. A conventional hedge based on price levels left the original pair exposed to the direction of energy prices, and its strategy lost 15.1\% between 2008 and 2026. With the hedge and the gap of Equation~\eqref{eq:gap} the same strategy gained 12.9\% (Appendix~B.2).

\subsection{Planned and additional measures}\label{sec:measures}
The study began with the question whether market stress predicts the risk or the outcome of a pairs trade. Three measures for this question were fixed before the prices of the test pairs were obtained.
\begin{itemize}\setlength{\itemsep}{2pt}
\item \emph{Temporary loss.} The decline of a position from its value at entry to its lowest value within 20 trading days, in percent. A second version, which was added later, ends on the day on which the gap closes. It excludes losses that an investor avoids by closing the position on that day.
\item \emph{Convergence.} The share of gaps that return within 40 trading days to their average of the signal day, which we call the \emph{original average}.
\item \emph{Investment performance.} The Sharpe ratio, a measure of return per unit of risk, of a strategy with stress signals, compared with the same strategy without them.
\end{itemize}
The recovery ratio, the comparisons with random movements, the 92 additional pairs, the comparison of trading costs, the test of a longer holding period and the rule for the size of positions were added later. Results that rest on them are \emph{exploratory}. They describe the data examined here and require confirmation with other data.

Averages over several pairs give each pair the same weight. Trades that begin in the same crisis are not independent, and conventional tests would overstate the evidence. We use three other methods for this reason. First, random movements show what the trading rule would report by chance (Section~\ref{sec:coin}). Second, a 95\% interval describes the precision of an estimate. It is obtained by drawing whole calendar years at random, together with all trades that began in them. Third, for questions about stress, the calendar of calm and stressed days is moved to other dates for all pairs together. The $p$-value is the share of these calendars that give a difference at least as far from zero as the actual one, so a small value indicates that chance is an unlikely explanation. The central results were calculated twice with separate programs (Appendix~B.17.3).

\section{Measuring recovery}\label{sec:exit}
\subsection{Two ways in which a trade can close}
The strategy closes a position when the gap meets its moving average. This can happen in two ways, because the gap can return to its earlier level or the average can move toward the gap. The second movement occurs because the average is calculated again every day, so prices from the time after the signal gradually replace the older ones.

The original distance between the gap and its average can be divided exactly into these two movements and a remainder. Let $g_0$ and $\bar g_0$ be the gap and its average on the signal day, and let $g_T$ and $\bar g_T$ be the same quantities on the day of the exit signal. All of them use the hedge of the signal day. Then
\begin{equation}
\underbrace{\,g_0-\bar g_0\,}_{\text{original distance}}=\underbrace{(g_0-g_T)}_{\text{movement of prices}}+\underbrace{(\bar g_T-\bar g_0)}_{\text{movement of the average}}+\underbrace{(g_T-\bar g_T)}_{\text{remaining distance}}.\label{eq:closing}
\end{equation}
The share of the original distance that prices have covered is the \emph{recovery ratio},
\begin{equation}
R=\frac{g_0-g_T}{g_0-\bar g_0}.\label{eq:ratio}
\end{equation}
A ratio of 100\% means that the gap has returned to its original average. A ratio of zero means that prices have made no progress, and a negative ratio means that the gap is wider than on the signal day. In the example of Figure~\ref{fig:trade} the ratio is $-192$\%. The \emph{average recovery} of a pair is its average movement of prices divided by its average distance. It relates the total movement that the closed trades of the pair received from prices to the total distance.

In the eleven test pairs 816 trades had an exit signal before the sample ended. In 81\% of them the signal occurred before the gap had returned to its original average. On the signal day the average distance was 2.03\% of the amount invested. Until the exit signal prices covered only 0.03 percentage points of this distance. The moving average moved toward the gap by 2.32 percentage points, which is more than the whole distance. The average recovery was 2\%, with a 95\% interval from $-6$\% to 9\%.

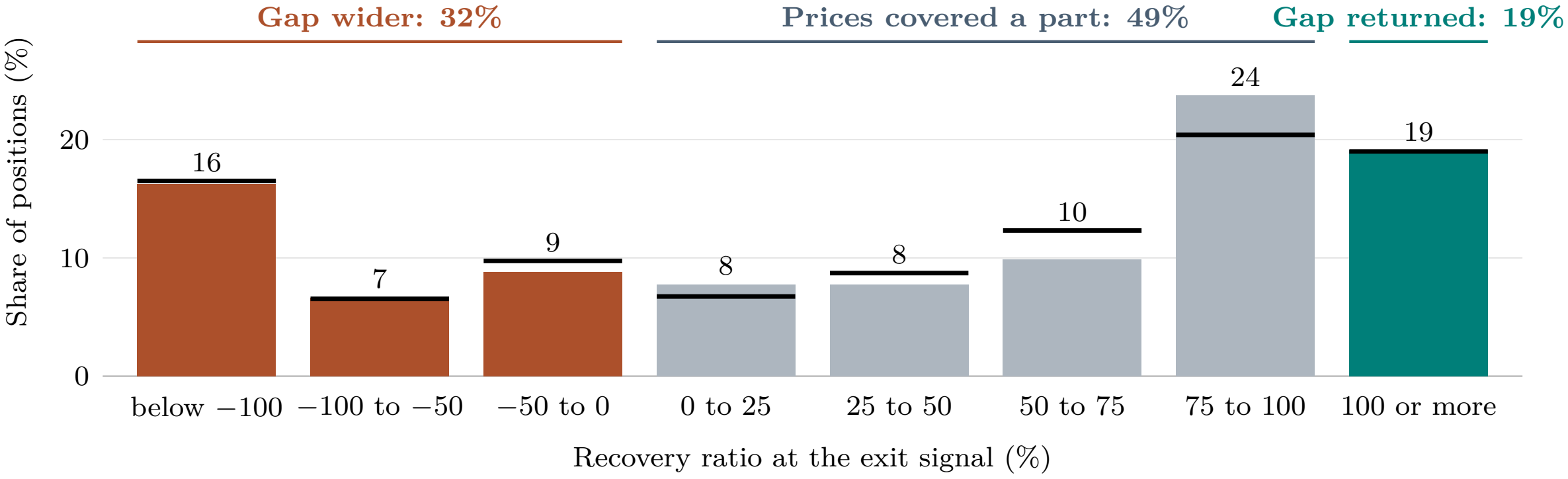
\begin{figure}[!htb]\centering
\begin{tikzpicture}
\begin{axis}[paper, width=14.2cm, height=3.9cm, xmin=-0.6, xmax=7.6, ymin=0, ymax=33, ytick={0,10,20}, xtick={0,...,7}, xticklabels={{below $-100$},{$-100$ to $-50$},{$-50$ to 0},{0 to 25},{25 to 50},{50 to 75},{75 to 100},{100 or more}}, xtick style={draw=none}, xlabel={Recovery ratio at the exit signal (\%)}, ylabel={Share of positions (\%)}, clip=false]
\fill[burnt] (axis cs:-0.40,0) rectangle (axis cs:0.40,16.27); \node[font=\scriptsize, anchor=south, inner sep=2.5pt] at (axis cs:0,16.51) {16};
\fill[burnt] (axis cs:0.60,0) rectangle (axis cs:1.40,6.65); \node[font=\scriptsize, anchor=south, inner sep=2.5pt] at (axis cs:1,6.65) {7};
\fill[burnt] (axis cs:1.60,0) rectangle (axis cs:2.40,8.83); \node[font=\scriptsize, anchor=south, inner sep=2.5pt] at (axis cs:2,9.75) {9};
\fill[slate!45] (axis cs:2.60,0) rectangle (axis cs:3.40,7.77); \node[font=\scriptsize, anchor=south, inner sep=2.5pt] at (axis cs:3,7.77) {8};
\fill[slate!45] (axis cs:3.60,0) rectangle (axis cs:4.40,7.74); \node[font=\scriptsize, anchor=south, inner sep=2.5pt] at (axis cs:4,8.72) {8};
\fill[slate!45] (axis cs:4.60,0) rectangle (axis cs:5.40,9.90); \node[font=\scriptsize, anchor=south, inner sep=2.5pt] at (axis cs:5,12.32) {10};
\fill[slate!45] (axis cs:5.60,0) rectangle (axis cs:6.40,23.74); \node[font=\scriptsize, anchor=south, inner sep=2.5pt] at (axis cs:6,23.74) {24};
\fill[tealblue] (axis cs:6.60,0) rectangle (axis cs:7.40,19.09); \node[font=\scriptsize, anchor=south, inner sep=2.5pt] at (axis cs:7,19.09) {19};
\draw[black, line width=1.3pt] (axis cs:-0.40,16.51) -- (axis cs:0.40,16.51);
\draw[black, line width=1.3pt] (axis cs:0.60,6.54) -- (axis cs:1.40,6.54);
\draw[black, line width=1.3pt] (axis cs:1.60,9.75) -- (axis cs:2.40,9.75);
\draw[black, line width=1.3pt] (axis cs:2.60,6.74) -- (axis cs:3.40,6.74);
\draw[black, line width=1.3pt] (axis cs:3.60,8.72) -- (axis cs:4.40,8.72);
\draw[black, line width=1.3pt] (axis cs:4.60,12.32) -- (axis cs:5.40,12.32);
\draw[black, line width=1.3pt] (axis cs:5.60,20.41) -- (axis cs:6.40,20.41);
\draw[black, line width=1.3pt] (axis cs:6.60,19.01) -- (axis cs:7.40,19.01);
\draw[burnt, line width=.8pt] (axis cs:-0.40,28.3) -- (axis cs:2.40,28.3); \node[font=\scriptsize\bfseries, text=burnt, anchor=south, inner sep=2.5pt] at (axis cs:1.0,28.3) {Gap wider: 32\%};
\draw[slate, line width=.8pt] (axis cs:2.60,28.3) -- (axis cs:6.40,28.3); \node[font=\scriptsize\bfseries, text=slate, anchor=south, inner sep=2.5pt] at (axis cs:4.5,28.3) {Prices covered a part: 49\%};
\draw[tealblue, line width=.8pt] (axis cs:6.60,28.3) -- (axis cs:7.40,28.3); \node[font=\scriptsize\bfseries, text=tealblue, anchor=south, inner sep=2.5pt] at (axis cs:7.0,28.3) {Gap returned: 19\%};
\end{axis}
\end{tikzpicture}
\caption{The recovery ratio of the test pairs at the exit signal. The bars show the actual positions, and the black lines show random movements of the same size. All pairs have the same weight. The two distributions are almost identical.}\label{fig:ratio}
\end{figure}

The average does not describe the typical trade (Figure~\ref{fig:ratio}). The average of the eleven median recovery ratios is 59\%, which means that prices covered more than half of the distance in the typical trade. In 32\% of the trades, however, the gap was wider at the exit than on the signal day. These adverse movements were large enough to offset the recoveries of all the other trades. The result of a strategy is the sum of all its trades, and the average is the relevant measure for this reason.

\subsection{Random movements as a benchmark}\label{sec:coin}
The interpretation of these results requires a benchmark, namely the result of the same rule if prices had no tendency to return. We keep the size of every daily movement of the gap after a signal and decide its direction at random, with equal probabilities for both directions. The exit rule is then applied to these simulated paths. For a fair comparison, the profit of the actual and of the simulated trades is measured in the same way, by the movement of the gap less 0.2\% for opening and closing the position.

The two sets of results are almost identical. On this common basis 64\% of the actual trades in the test pairs earned a profit after costs, compared with 63\% of the simulated ones. The actual result of the two funds, which is what an investor receives, gives the same share of 64\%. Early exits are about equally frequent in both cases, and the trades last 38 trading days on average. None of the differences is statistically significant (Appendix~B.5.3).

The agreement shows that a high share of profitable trades can be a property of the exit rule. The rule ends a trade as soon as the gap approaches the average, so small gains are frequent. When the gap moves away from the average, the trade remains open and the loss can grow. The profitable positions earned 1.3\% on average after costs, and the others lost 3.0\%. The finding is not specific to the moving average. With five other exit rules the share of profitable trades lies between 47\% and 76\%, and random movements reproduce each value within about two percentage points (Figure~\ref{fig:rules} in Appendix~\ref{app:details}). The average recovery lies between 0\% and 4\% under all six rules.

The average recovery is better suited to comparisons of this kind. If the movements of a gap have no predictable direction, its expected movement between the signal and the exit is zero. This holds for every exit rule that uses only past prices and ends within a fixed time \citep{williams}. A value close to zero has the same meaning under every rule, whereas the share of profitable trades has no such reference point.

\subsection{The range of chance of a single pair}\label{sec:recoveryscale}
A single pair has few trades, so its average recovery can differ from zero by chance. For this reason we calculate a \emph{range of chance} for every pair. Each of its trades receives a random path with movements of the actual size, and the average recovery of the complete record is calculated. This procedure is repeated 20,000 times, and the range contains 95\% of the resulting values. If the average recovery of a pair lies above its range, we say that the pair has recovered \emph{beyond chance}.

The range has to be calculated separately for each pair. In the test pairs, with 67 to 81 trades, its upper end lies between 30\% and 34\%. For two funds of mortgage-backed securities with 69 trades it is 152\%, because their daily movements are large in relation to the gap. The average recovery of these funds was 93\%. In a test pair such a value would be strong evidence of a recovery, but here it lies within the range of chance. A common threshold for all pairs could lead to wrong conclusions. For this reason the range is simulated from the movements of the pair under examination. Appendix~B.5.3 derives a formula that uses the same movements and needs no simulation. It gives the same classification for 102 of the 103 pairs.

Artificial gaps with a known tendency to return provide a second reference. A gap that covers half of its distance to the average within 20 trading days would lead to an average recovery of 63\% under the same rule. About 20 closed trades would be sufficient to distinguish this value from the result of random movements (Table~\ref{tab:scale}).

\section{Evidence from 103 pairs}\label{sec:evidence}
\subsection{Recovery and profit}\label{sec:both}
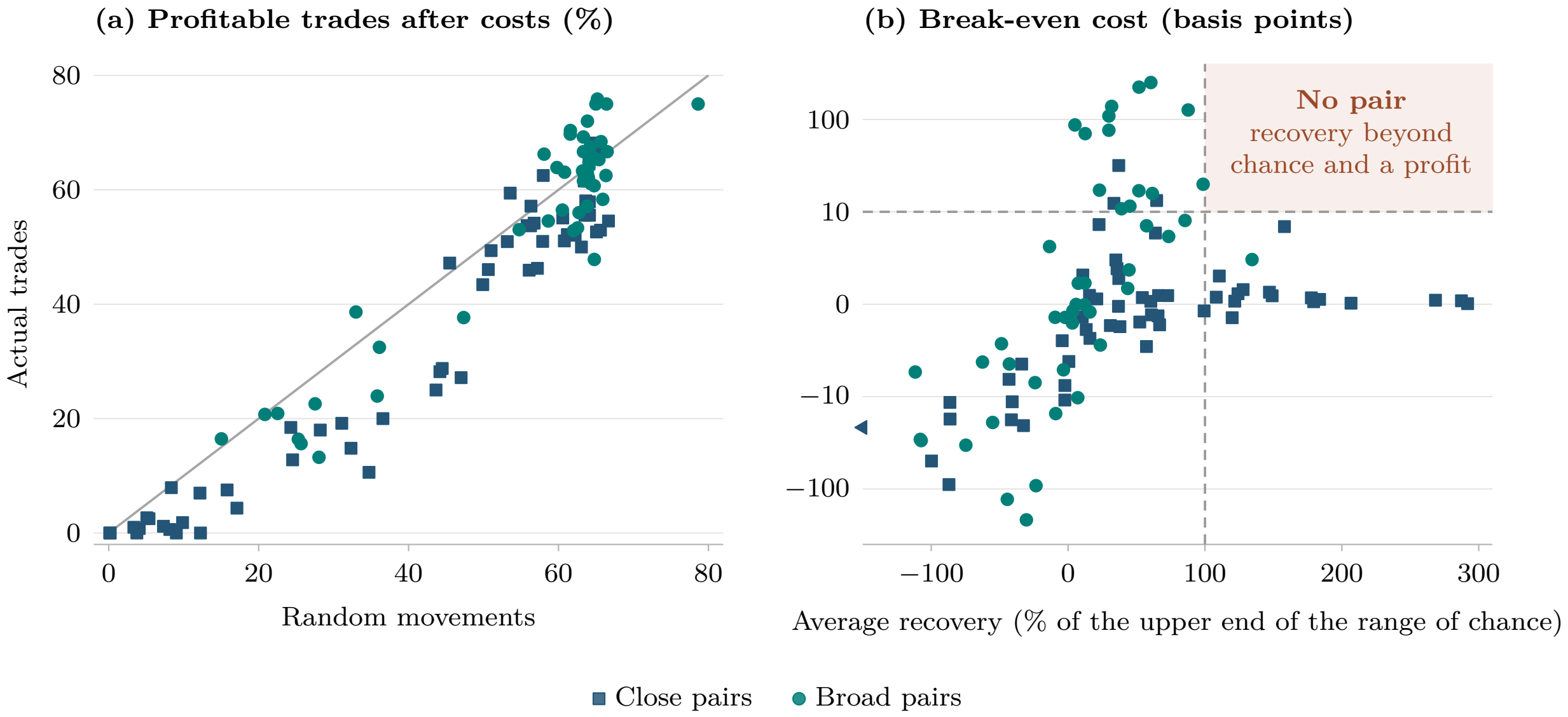
\begin{figure}[!htb]\centering
\begin{tikzpicture}
\begin{groupplot}[group style={group size=2 by 1, horizontal sep=1.45cm}, paper, width=6.55cm, height=5.0cm, title style={font=\scriptsize\bfseries}, clip=false]
\nextgroupplot[title={(a) Profitable trades after costs (\%)}, xmin=-2, xmax=82, ymin=-2, ymax=82, xtick={0,20,40,60,80}, ytick={0,20,40,60,80}, xlabel={Random movements}, ylabel={Actual trades}]
\draw[gray!70, line width=.7pt] (axis cs:0,0) -- (axis cs:80,80);
\addplot[only marks, mark=square*, mark size=1.7pt, navy] coordinates {(5.08,2.667) (8.35,7.927) (28.22,18.000) (50.64,46.053) (45.49,47.191) (24.53,12.791) (49.90,43.421) (51.01,49.367) (4.07,0.794) (0.13,0.000) (7.30,1.176) (8.15,0.610) (17.10,4.348) (5.37,2.500) (15.79,7.527) (12.17,6.977) (31.09,19.178) (36.58,20.000) (44.18,28.205) (44.49,28.767) (3.35,1.000) (9.85,1.818) (56.09,45.946) (57.19,46.269) (43.66,25.000) (0.20,0.000) (3.75,0.000) (9.02,0.000) (12.24,0.000) (47.01,27.160) (32.32,14.815) (57.89,50.980) (55.82,53.750) (60.57,55.072) (62.22,52.055) (53.56,59.420) (64.07,64.516) (53.17,50.943) (66.67,54.545) (57.97,62.500) (56.75,54.167) (34.72,10.606) (56.28,53.704) (64.12,57.895) (60.78,51.064) (64.90,68.182) (63.87,57.143) (56.33,57.143) (63.64,58.065) (63.54,55.556) (61.18,52.174) (65.07,52.632) (65.60,52.941) (63.43,61.538) (65.18,66.667) (63.06,50.000) (64.14,55.556)};
\addplot[only marks, mark=*, mark size=1.8pt, tealblue] coordinates {(63.85,62.857) (64.07,64.706) (61.57,69.737) (63.33,66.667) (61.59,70.370) (62.00,52.857) (64.22,67.500) (63.83,57.143) (63.21,63.291) (64.61,65.672) (63.98,62.162) (15.03,16.456) (25.66,15.625) (28.05,13.235) (35.82,23.944) (47.35,37.662) (20.83,20.732) (36.11,32.468) (22.54,20.896) (25.29,16.393) (27.53,22.581) (60.52,56.452) (62.54,53.333) (63.32,69.231) (65.39,65.278) (64.05,64.062) (32.98,38.636) (60.81,63.077) (58.08,66.234) (59.79,63.889) (54.76,53.030) (64.27,61.111) (65.67,68.421) (65.91,58.333) (63.33,61.538) (63.86,72.000) (64.76,60.714) (64.78,47.826) (66.33,62.500) (64.99,75.000) (66.49,66.667) (78.63,75.000) (65.19,75.862) (66.41,75.000) (58.64,54.545) (62.74,56.000)};
\nextgroupplot[title={(b) Break-even cost (basis points)}, xmin=-150, xmax=310, ymin=-2.6, ymax=2.6, xtick={-100,0,100,200,300}, ytick={-2,-1,0,1,2}, yticklabels={$-100$,$-10$,0,10,100}, xlabel={Average recovery (\% of the upper end of the range of chance)}, legend style={at={(-0.13,-0.27)}, anchor=north, legend columns=2, /tikz/every even column/.append style={column sep=10pt}}]
\fill[burnt!9] (axis cs:100,1) rectangle (axis cs:310,2.6); \draw[gray!80, densely dashed, line width=.7pt] (axis cs:-150,1) -- (axis cs:310,1); \draw[gray!80, densely dashed, line width=.7pt] (axis cs:100,-2.6) -- (axis cs:100,2.6);
\node[font=\scriptsize, text=burnt!90!black, align=center] at (axis cs:207,1.84) {\textbf{No pair}\\recovery beyond\\chance and a profit};
\addplot[only marks, mark=square*, mark size=1.7pt, navy] coordinates {(179.38,0.027) (183.74,0.052) (119.87,-0.146) (15.64,0.096) (158.07,0.840) (66.10,0.094) (37.86,-0.243) (60.43,0.031) (99.38,-0.073) (206.70,0.011) (177.71,0.069) (268.40,0.043) (60.87,-0.115) (10.31,-0.139) (149.08,0.091) (65.71,-0.126) (36.81,-0.023) (54.23,0.072) (110.48,0.305) (72.77,0.093) (287.37,0.037) (291.88,0.006) (0.56,-0.620) (-86.35,-1.063) (127.86,0.158) (-567.85,-1.334) (121.76,0.033) (30.90,-0.231) (108.25,0.076) (57.25,-0.458) (124.13,0.113) (20.97,0.057) (52.37,-0.193) (63.82,0.770) (35.77,0.384) (37.03,0.278) (10.75,0.316) (15.96,-0.370) (-33.91,-0.648) (64.71,1.122) (13.24,-0.274) (147.09,0.130) (66.87,-0.223) (-4.29,-0.395) (-86.22,-1.243) (33.47,1.092) (-32.59,-1.314) (22.61,0.862) (-41.44,-1.251) (-43.14,-0.813) (34.86,0.479) (-40.83,-1.056) (-2.38,-1.037) (-2.33,-0.880) (37.01,1.501) (-99.80,-1.697) (-87.03,-1.952)}; \addlegendentry{\hspace{1pt}Close pairs}
\addplot[only marks, mark=*, mark size=1.8pt, tealblue] coordinates {(-55.11,-1.280) (-74.70,-1.526) (39.03,1.033) (-3.38,-0.710) (98.65,1.298) (5.88,-0.003) (51.71,1.228) (7.43,0.227) (61.57,1.198) (-24.12,-0.849) (-9.05,-1.184) (11.85,-0.007) (-48.68,-0.428) (-62.53,-0.626) (-42.93,-0.647) (15.96,-0.084) (43.57,0.171) (44.51,0.371) (3.51,-0.070) (-111.66,-0.734) (-9.47,-0.142) (3.13,-0.203) (-107.95,-1.463) (-13.56,0.624) (45.16,1.061) (22.93,1.234) (134.39,0.483) (-2.13,-0.143) (85.42,0.906) (57.31,0.849) (12.31,0.228) (-23.44,-1.964) (7.06,-1.012) (12.46,1.846) (60.47,2.399) (29.78,1.883) (51.80,2.349) (-30.47,-2.334) (-44.41,-2.112) (87.73,2.102) (4.99,1.940) (23.57,-0.442) (31.81,2.141) (29.80,2.037) (73.47,0.733) (-107.32,-1.476)}; \addlegendentry{\hspace{1pt}Broad pairs}
\addplot[only marks, mark=triangle*, mark options={rotate=90}, mark size=2.3pt, navy] coordinates {(-150,-1.334)};
\end{groupplot}
\end{tikzpicture}
\caption{The 103 pairs in comparison with random movements. Panel (a) compares the share of profitable trades with that of random movements of the same size, both measured by the movement of the gap after costs. In panel (b) a value above 100 on the horizontal axis is a recovery beyond chance, and a break-even cost above the assumed 10 basis points per dollar traded is a profit after costs. The vertical scale is logarithmic beyond 10 basis points. The triangle marks one pair to the left of the scale.}\label{fig:types}
\end{figure}

Table~\ref{tab:types} reports the results by type of fund. Seventeen of the 103 pairs recovered beyond chance (Figure~\ref{fig:types}b). To determine whether this number is unusual, we simulate all pairs together. For each trading day a random draw decides whether the movements of all pairs on that day keep their direction or are reversed, so the relationships among the pairs are preserved. In 2,000 such simulations random movements led to 2.8 pairs beyond chance on average and to at most seven in 95\% of the cases. The actual number was never reached, so recoveries are far more frequent than chance implies.

\begin{table}[!htb]\centering\footnotesize
\caption{Results by type of fund, July 2008 to December 2026}\label{tab:types}
\setlength{\tabcolsep}{2.8pt}
\begin{tabular}{@{}lrrrrrrrrrr@{}}\toprule
 & & Closed & Gap & \multicolumn{3}{c}{Recovery (\%)} & Beyond & \multicolumn{2}{c}{Profitable (\%)} & Result\\\cmidrule(lr){5-7}\cmidrule(lr){9-10}
 & Pairs & trades & (\%) & Observed & 95\% interval & Captured & chance & Actual & Random & (\%)\\\midrule
\multicolumn{11}{@{}l}{\emph{Broad pairs: a broad fund and one of its parts}}\\
\quad U.S. equities$^{a}$ & 11 & 816 & 2.03 & 2 & $-6$ to 9 & $-1$ & 0 & 64 & 63 & $-0.23$\\
\quad Bonds & 10 & 708 & 0.33 & $-7$ & $-28$ to 12 & $-14$ & 0 & 22 & 28 & $-0.24$\\
\quad Commodities & 5 & 297 & 2.11 & $-4$ & $-26$ to 13 & $-6$ & 0 & 62 & 63 & $-0.18$\\
\quad Currencies & 5 & 368 & 0.85 & 19 & $-3$ to 34 & 14 & 1 & 57 & 53 & $-0.11$\\
\quad Crypto funds & 4 & 62 & 9.44 & 9 & $-6$ to 22 & 8 & 0 & 62 & 65 & 0.89\\
\quad Coins, traded directly & 9 & 212 & 9.48 & 12 & $-25$ to 36 & 12 & 0 & 68 & 67 & 0.72\\
\quad Real estate & 2 & 127 & 1.39 & $-11$ & $-68$ to 23 & $-10$ & 0 & 55 & 61 & $-0.43$\\
\multicolumn{11}{@{}l}{\emph{Close pairs: two funds of different sponsors for the same segment}}\\
\quad U.S. equities$^{b}$ & 8 & 820 & 0.36 & 53 & 33 to 68 & 5 & 4 & 28 & 33 & $-0.18$\\
\quad Bonds & 12 & 1,123 & 0.20 & 53 & 31 to 71 & $-2$ & 5 & 10 & 19 & $-0.20$\\
\quad Commodities & 4 & 506 & 0.53 & 52 & 13 to 73 & $-8$ & 2 & 24 & 32 & $-0.29$\\
\quad Currencies & 1 & 52 & 0.34 & 68 & 42 to 88 & 9 & 1 & 25 & 44 & $-0.17$\\
\quad Crypto funds & 4 & 48 & 0.09 & $-101$ & $-134$ to 123 & $-201$ & 2 & 0 & 6 & $-0.30$\\
\quad \quad without GBTC--IBIT & 3 & 46 & 0.09 & 93 & 50 to 123 & $-12$ & 2 & 0 & 8 & $-0.21$\\
\quad Real estate & 3 & 213 & 0.47 & 28 & 7 to 47 & $-5$ & 1 & 31 & 46 & $-0.22$\\
\quad Themes & 25 & 898 & 1.23 & 1 & $-17$ to 13 & $-8$ & 1 & 55 & 60 & $-0.34$\\
\bottomrule
\end{tabular}
\note{Every pair has the same weight within its group. The gap is the average distance from the original average on the signal day. The gap and the result after costs are measured in percent of the amount invested, and the recovery in percent of the gap. The observed recovery extends from the signal to the exit signal, and the captured recovery from the opening to the closing of the position (Section~\ref{sec:capture}). Beyond chance is the number of pairs whose observed recovery exceeds their own range of chance. The shares of profitable trades are measured by the movement of the gap less 0.2\%, for the actual trades and for random movements. The result is that of the two assets after costs of 10 basis points per dollar traded. $^{a}$~The test pairs. $^{b}$~The first nine close pairs without the two gold funds.}
\end{table}

A second check concerns the number of tests. When 103 pairs are tested, two or three of them would be expected to exceed their range by chance. The procedure of \citet{bh} limits the expected share of such false discoveries to 5\%, and sixteen of the seventeen pairs remain. A stricter correction, which holds for every form of dependence among the tests \citep{by}, leaves eleven.

In contrast, the number of profitable pairs is not unusual. After costs of 10 basis points per dollar traded, seventeen pairs had a positive average result. Random movements led to 22 such pairs on average, with a range from 13 to 30. Eight of the seventeen profitable pairs consist of crypto-assets, whose gaps are wide. The 33 broad pairs of traditional funds lost 0.22\% per trade on average, and the 13 broad pairs of crypto-assets gained 0.77\%. An average over all broad pairs depends on the crypto-assets and should not be applied to other funds.

No pair belongs to both groups. This result describes the present sample and is not significant in itself, because random movements led to no pair with both properties in 20\% of the simulations. It also depends on the settings of the rule. With five other lengths of the moving average and two other entry thresholds at most two pairs had both properties, and in five of these seven versions no pair did (Table~B58). One pair, which combines the financial sector and insurance companies, lies close to the limit. It earned a profit, and its recovery of 31\% is slightly below the upper end of its range of chance, 32\%.

Random movements also reproduce most of the differences in the share of profitable trades (Figure~\ref{fig:types}a). This share ranges from zero to 76\% across the pairs, and its correlation with the share of random movements is 0.96. The agreement is close but not exact. The average absolute difference is 6.6 percentage points, and 76\% of the pairs lie within ten points of their random value (46\% within five). In close pairs the actual share is seven points lower on average, because their prices often recover on the day after the signal, before the position is opened.

\subsection{The size of the gap}\label{sec:size}
The size of the gap is related to recovery and to profit in opposite directions (Table~\ref{tab:size}). Recoveries beyond chance are concentrated among the pairs with an average gap of less than 0.5\%, and no such pair earned a profit after costs. Profits are concentrated among the pairs with an average gap of at least 1\%, and none of them recovered beyond chance.

\begin{table}[!htb]\centering\footnotesize
\caption{Recovery and profit by the size of the gap}\label{tab:size}
\setlength{\tabcolsep}{8pt}
\begin{tabular}{@{}lrrrrrr@{}}\toprule
Average gap of & & Recovery & Profit & & \multicolumn{2}{c}{Average recovery (\%)}\\\cmidrule(l){6-7}
the pair & Pairs & beyond chance & after costs & Both & Observed & Captured\\\midrule
Below 0.25\% & 20 & 11 & 0 & 0 & 72 & $-2$\\
0.25\% to 0.5\% & 17 & 5 & 0 & 0 & 19 & $-6$\\
0.5\% to 1\% & 17 & 1 & 1 & 0 & 15 & 4\\
1\% to 2\% & 27 & 0 & 4 & 0 & $-5$ & $-8$\\
2\% and more & 22 & 0 & 12 & 0 & 4 & 3\\
\midrule All pairs & 103 & 17 & 17 & 0 & 18 & $-2$\\\bottomrule
\end{tabular}
\note{The average gap is the average distance from the original average on the signal day, in percent of the amount invested. The limits of the classes were chosen before the pairs were counted. Profits are measured after costs of 10 basis points per dollar traded. The averages in the last two columns give each pair the same weight and leave out GBTC--IBIT, which has only two closed trades.}
\end{table}

This pattern is stable across the settings of the rule. In all eight versions no pair with an average gap of more than 1\% recovered beyond chance. The dividing line of 1\% was chosen after the results were known, so it describes this sample. The absence of recoveries among wide gaps is not conclusive in itself. In the 49 pairs of this kind random movements would lead to only about one recovery beyond chance, and the actual number of zero does not differ reliably from it. The data contain strong evidence that many narrow gaps closed, and no evidence that wide gaps did.

The pattern agrees with the reasoning of Section~\ref{sec:mechanism}. Where one fund can replace the other, gaps close and competition keeps them small. Where the funds are only related, gaps are wide and prices did not return reliably. This explanation remains an interpretation, because the transactions that close a gap are not observed.

\subsection{Findings for each type of fund}\label{sec:bytype}
\emph{U.S. equities.} None of the eleven test pairs recovered beyond chance. The recovery was larger in pairs with a closer relationship. Two funds for the same stock index returned completely to their original average, and two funds for the same sector with different indexes covered 35\% of the gap.

\emph{Bonds.} Two funds for the same segment covered 53\% of the gap on average (95\% interval 31\% to 71\%), and five of the twelve pairs exceed the range of chance. The average gap of 0.20\%, however, was only as large as the cost of opening and closing a position. Between the total bond market and its parts prices did not return ($-7$\%). The parts differ in maturity and in credit risk, and a gap between them can reflect a lasting change of interest rates.

\emph{Commodities.} The result depends on the holdings of the funds. Two funds that store gold or silver returned completely, with recoveries of 120\% and 126\%. Two funds that hold futures contracts did not. The crude oil funds USO and DBO select their contracts in different ways \citep{etfcom}, and their average recovery was $-38$\%.

\emph{Currencies.} Among the traditional funds, a basket of six currencies and its parts came closest to a profitable recovery. The average recovery was 19\%, although the interval includes zero ($-3$\% to 34\%). The average trade lost 0.11\% after costs, the smallest loss of these groups, and would have broken even at a cost of 5 basis points per dollar traded. The pair with the euro, the largest part of the basket, exceeds the range of chance and is the only broad pair that does.

\emph{Crypto-assets.} Two funds for the same coin returned completely when their fees were equal. The iShares and Fidelity funds charge 0.25\% a year \citep{taubebtc,taubeeth}, and their average recovery was 124\% for Bitcoin and 119\% for Ether. The older Grayscale funds charge 1.50\% and 2.50\%. The difference in fees lowers their prices slightly every day in comparison with the cheaper funds, and neither of their pairs exceeds the range of chance. One trade between the two Bitcoin funds with different fees remained open for 408 trading days, and at the exit the gap was 15 times as wide as on the signal day. This pair has only two closed trades, but it changes the average recovery of the four close pairs from 93\% to $-101$\%. We report both values, because neither describes the group well. Between different coins 68\% of the trades earned a profit, compared with 67\% of the simulated ones.

\emph{Real estate.} Two funds for the same segment covered 28\% of the gap (7\% to 47\%). A broad fund and the funds for residential property and mortgage finance showed no recovery ($-11$\%), but this result rests on only two pairs.

\emph{Themes.} The common name of a theme provides little information about the relationship of two prices. The 25 pairs include funds for semiconductors, clean energy, cybersecurity, robotics and artificial intelligence. Their average recovery was 1\% ($-17$\% to 13\%), as low as that of a sector and one of its industries. Two funds for the same theme often select different companies, which is a possible explanation. One of the 25 pairs exceeds the range of chance.

\section{From recovery to profit}\label{sec:execution}
\subsection{Observed and captured recovery}\label{sec:capture}
An investor cannot trade at the price that gives the signal. The signal is observed at the close of a day, and the position is opened at the next close. The exit signal is observed at a later close, and the position is closed one trading day afterwards. We call the movement of prices from the signal to the exit signal the \emph{observed recovery}, and the movement from the opening to the closing of the position the \emph{captured recovery}. The difference has two parts, both measured as a share of the original gap,
\begin{equation}
\text{captured}=\text{observed}-\text{movement before the opening}+\text{movement after the exit signal}.\label{eq:capture}
\end{equation}

\begin{figure}[!htb]\centering
\begin{tikzpicture}
\begin{groupplot}[group style={group size=2 by 1, horizontal sep=1.5cm}, paper, height=4.3cm, title style={font=\scriptsize\bfseries}, xtick style={draw=none}, x tick label style={font=\scriptsize, align=center}, clip=false]
\nextgroupplot[title={(a) Share of the original gap (\%)}, width=7.2cm, xmin=-0.55, xmax=3.55, ymin=0, ymax=102, ytick={0,20,40,60,80}, xtick={0,1,2,3}, xticklabels={Observed\\recovery,Before the\\opening,After the\\exit signal,Captured\\recovery}]
\fill[tealblue] (axis cs:-0.33,0.00) rectangle (axis cs:0.33,86.66);
\draw[gray!75, line width=.5pt] (axis cs:0.33,86.66) -- (axis cs:0.67,86.66);
\fill[burnt!75] (axis cs:0.67,40.72) rectangle (axis cs:1.33,86.66);
\draw[gray!75, line width=.5pt] (axis cs:1.33,40.72) -- (axis cs:1.67,40.72);
\fill[burnt!75] (axis cs:1.67,10.94) rectangle (axis cs:2.33,40.72);
\draw[gray!75, line width=.5pt] (axis cs:2.33,10.94) -- (axis cs:2.67,10.94);
\fill[navy] (axis cs:2.67,0.00) rectangle (axis cs:3.33,10.94);
\node[font=\scriptsize\bfseries, anchor=south, inner sep=2.5pt, text=black] at (axis cs:0,86.66) {87};
\node[font=\scriptsize\bfseries, anchor=south, inner sep=2.5pt, text=black] at (axis cs:1,86.66) {$-46$};
\node[font=\scriptsize\bfseries, anchor=south, inner sep=2.5pt, text=black] at (axis cs:2,40.72) {$-30$};
\node[font=\scriptsize\bfseries, anchor=south, inner sep=2.5pt, text=black] at (axis cs:3,10.94) {11};
\nextgroupplot[title={(b) Basis points per trade}, width=7.2cm, xmin=-0.55, xmax=3.55, ymin=-23, ymax=19, ytick={-20,-10,0,10}, yticklabels={$-20$,$-10$,0,10}, xtick={0,1,2,3}, xticklabels={At signal\\prices,One day\\later,Trading\\costs,After\\costs}]
\draw[gray!70, line width=.6pt] (axis cs:-0.55,0) -- (axis cs:3.55,0);
\fill[tealblue] (axis cs:-0.33,0.00) rectangle (axis cs:0.33,13.57);
\fill[navy] (axis cs:0.67,0.00) rectangle (axis cs:1.33,2.74);
\draw[gray!75, line width=.5pt] (axis cs:1.33,2.74) -- (axis cs:1.67,2.74);
\fill[burnt!75] (axis cs:1.67,-17.27) rectangle (axis cs:2.33,2.74);
\draw[gray!75, line width=.5pt] (axis cs:2.33,-17.27) -- (axis cs:2.67,-17.27);
\fill[burnt] (axis cs:2.67,-17.27) rectangle (axis cs:3.33,0.00);
\node[font=\scriptsize\bfseries, anchor=south, inner sep=2.5pt, text=black] at (axis cs:0,13.57) {13.6};
\node[font=\scriptsize\bfseries, anchor=south, inner sep=2.5pt, text=black] at (axis cs:1,2.74) {2.7};
\node[font=\scriptsize\bfseries, anchor=south, inner sep=2.5pt, text=black] at (axis cs:2,2.74) {$-20$};
\node[font=\scriptsize\bfseries, anchor=north, inner sep=2.5pt, text=black] at (axis cs:3,-17.27) {$-17.3$};
\end{groupplot}
\end{tikzpicture}
\caption{Observed and captured recovery of the seventeen pairs with a recovery beyond chance. Panel (a) begins with the movement of prices from the signal to the exit signal. The position does not receive the movement before its opening, which takes place one day after the signal, and it bears the movement between the exit signal and the closing one day later. Panel (b) shows the average gain at the closing prices of the signals, which no investor can obtain, and the gain at the closing prices one day later. The last bar is the result after costs of 10 basis points per dollar bought or sold. Values are rounded.}\label{fig:capture}
\end{figure}
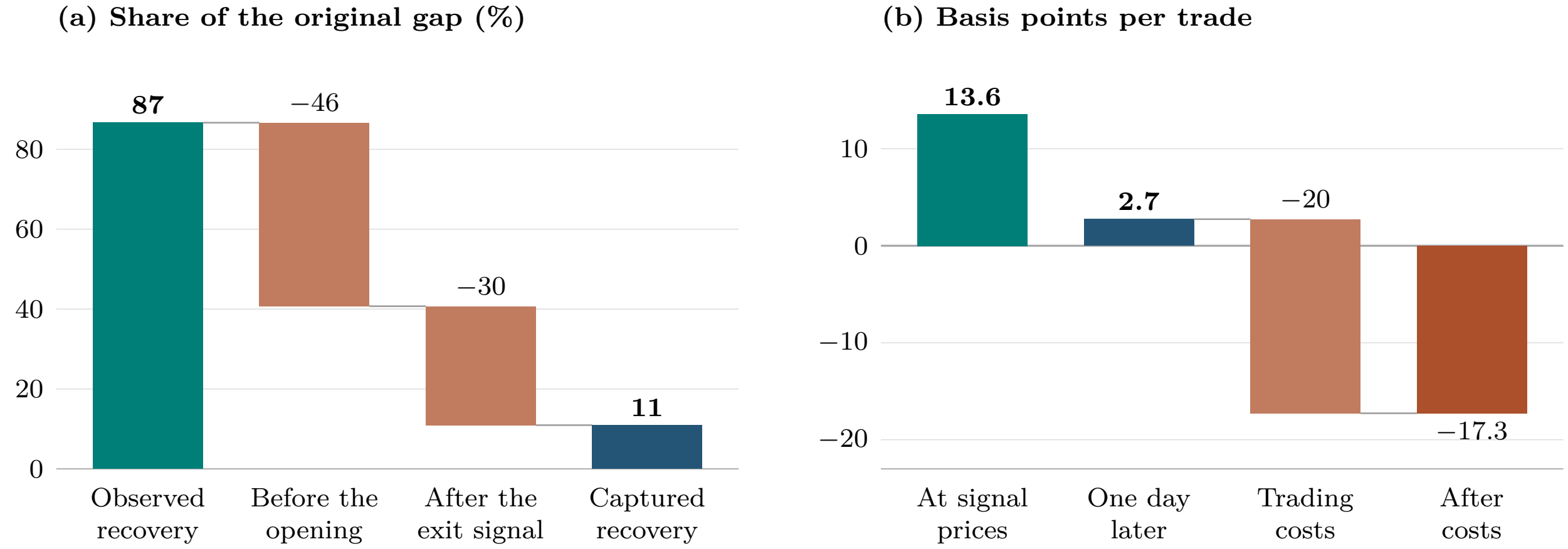

Figure~\ref{fig:capture} shows this difference for the seventeen pairs with a recovery beyond chance. Prices covered 87\% of the gap between the signal and the exit signal. Of this, 46 percentage points occurred on the first day, before the position was opened. After the exit signal the gap widened again by 30 points before the position was closed. As a result, the position received only 11\% of the gap.

The same difference can be expressed in basis points of the amount invested. At the closing prices of the signals the average trade would have gained 13.6 basis points, and at the closing prices one day later it gained 2.7. Opening and closing the position cost 20 basis points. After costs the average trade lost 17.3 basis points, or about \$17 for every \$10,000 invested.

\begin{table}[!htb]\centering\footnotesize
\caption{Observed recovery, captured recovery and result of a trade}\label{tab:capture}
\setlength{\tabcolsep}{4pt}
\begin{tabular}{@{}lrrrrrrrr@{}}\toprule
 & & \multicolumn{4}{c}{Share of the original gap (\%)} & \multicolumn{3}{c}{Basis points per trade}\\\cmidrule(lr){3-6}\cmidrule(l){7-9}
 & & Observed & Before & After the & Captured & Without & Before & After\\
 & Pairs & recovery & opening & exit signal & recovery & delay & costs & costs\\\midrule
Pairs with a recovery beyond chance & 17 & 87 & $-46$ & $-30$ & 11 & 13.6 & 2.7 & $-17.3$\\
\quad of these, same assets & 3 & 111 & $-69$ & $-33$ & 10 & 9.2 & 0.8 & $-19.2$\\
Close pairs without GBTC--IBIT & 56 & 31 & $-20$ & $-15$ & $-4$ & $-0.1$ & $-6.5$ & $-26.5$\\
Broad pairs of traditional funds & 33 & 0 & $-1$ & $-3$ & $-4$ & $-0.2$ & $-2.2$ & $-22.2$\\
Broad pairs of crypto-assets & 13 & 11 & 0 & $-1$ & 11 & 121.7 & 98.1 & 77.3\\
\bottomrule
\end{tabular}
\note{Averages with the same weight for each pair. The first four columns of numbers after the number of pairs follow Equation~\eqref{eq:capture}. The column Without delay contains the gain of a position that is opened at the closing price of the signal and closed at that of the exit signal, before costs. No investor can place these orders, because the signals are known only after the close. The result after costs assumes 10 basis points per dollar traded. The first group overlaps with the others. The average of all 46 broad pairs after costs is 5.9 basis points and depends on the crypto-assets, whose gaps are wide.}
\end{table}

The seventeen pairs were selected by their recovery, which raises its average. Two comparisons avoid this effect. First, the three pairs of funds with the same assets were chosen for their holdings, before their results were known. Their prices covered 111\% of the gap, and their positions received 10\% (Table~\ref{tab:capture}). Second, pairs were selected with the first half of their trades, and their recovery was measured with the second half. Eighteen pairs exceed their range of chance in the first half. In the second half their prices covered 60\% of the gap, and the positions received $-3$\% (Appendix~B.18).

A part of the movement on the first day may not represent a recovery at all. The last trades of two funds can occur at different moments, so one of the two closing prices can be outdated. The correction of such a price on the next day is not available to an investor who trades at the close. A test of mean reversion that uses only closing prices can for this reason support a strategy that no investor can carry out. The recovery has to be calculated a second time with prices at which an investor can trade.

\subsection{Trading costs}\label{sec:costs}
The preceding results assume a cost of 10 basis points, or \$1 per \$1,000, for every dollar bought or sold. This assumption is higher than the cost of trading the largest funds, and it may be lower than the cost of trading small funds. Table~\ref{tab:costs} repeats the comparison for costs between zero and 20 basis points.

\begin{table}[!htb]\centering\footnotesize
\caption{Recovery and profit at different trading costs, 103 pairs}\label{tab:costs}
\setlength{\tabcolsep}{9pt}
\begin{tabular}{@{}lrrrrrr@{}}\toprule
 & \multicolumn{6}{c}{Cost for each dollar bought or sold (basis points)}\\\cmidrule(l){2-7}
 & 0 & 1 & 2 & 5 & \textbf{10} & 20\\\midrule
\multicolumn{7}{@{}l}{\emph{Pairs with a profit after costs}}\\
\quad Actual & 53 & 37 & 33 & 24 & 17 & 9\\
\quad Random movements, average & 59 & 51 & 44 & 32 & 22 & 13\\
\multicolumn{7}{@{}l}{\emph{Pairs with a recovery beyond chance and a profit after costs}}\\
\quad Actual & \textbf{16} & \textbf{6} & \textbf{3} & \textbf{1} & \textbf{0} & \textbf{0}\\
\quad Random movements, average & 2.8 & 2.7 & 2.5 & 2.1 & 1.7 & 1.2\\
\quad Random movements, 95\% range & 0 to 7 & 0 to 7 & 0 to 6 & 0 to 5 & 0 to 5 & 0 to 4\\\bottomrule
\end{tabular}
\note{Opening and closing a position costs about twice the stated value in percent of the amount invested. The number of pairs with a recovery beyond chance is 17 at every cost. The averages and ranges of random movements come from 2,000 joint simulations of all pairs. The paper uses 10 basis points.}
\end{table}

Even low costs eliminate most of the remaining profit. Without costs, sixteen of the seventeen recovering pairs had a positive average result, far more than random movements imply. A cost of one basis point per dollar traded eliminates the profit in ten of them. Three pairs remain profitable at 2 basis points, one at 5 and none at 10. From one basis point upward the number does not differ reliably from chance. The sixteen pairs with a profit before costs are not the same as the sixteen that remain after the correction for 103 tests, although fifteen pairs belong to both groups.

The pair that remains profitable at 5 basis points consists of two funds for the financial sector (XLF and IYF), and its average profit was 0.07\% per trade. Fees for borrowed shares, the cost of financing and the influence of large orders on prices are not included and would reduce the results further.

In summary, the recoveries of the seventeen pairs exceed chance, but their profits exist only for an investor whose costs are close to zero. Such investors are probably the ones whose trades close the gaps. In the whole sample the number of profitable pairs lies below the average of random movements at every cost. The profits that remain at high costs come mainly from crypto-assets, which account for eight of the nine profitable pairs at 20 basis points.

\subsection{Longer holding periods}\label{sec:waiting}
An investor whose position has not recovered can close it after a certain time or hold it in the expectation of a later recovery. We compare these alternatives on day 40 after the signal, when 28\% of all positions had no exit signal. Such a position could be closed at the next close, on day 41, or it could be held until the rule closed it. The horizon of 40 trading days was fixed at the beginning of the study. If the movements of the gaps have no predictable direction, the expected change after day 41 is zero.

\begin{table}[!htb]\centering\footnotesize
\caption{Positions that were still open after 40 trading days}\label{tab:waiting}
\setlength{\tabcolsep}{4.2pt}
\begin{tabular}{@{}lrrrrrrrr@{}}\toprule
 & & & Result & \multicolumn{3}{c}{Change until the exit (\%)} & Further & Further\\\cmidrule(lr){5-7}
 & Number & Share & by day 41 & Average & 95\% interval & Gains & decline & days\\\midrule
Eleven test pairs & 306 & 37 & $-2.53$ & $-0.05$ & $-0.38$ to 0.23 & 65 & 2.22 & 30\\
Broad pairs of traditional funds & 843 & 36 & $-1.68$ & $-0.01$ & $-0.16$ to 0.14 & 64 & 1.42 & 31\\
Broad pairs of crypto-assets & 106 & 38 & $-10.83$ & 0.84 & $-3.95$ to 3.82 & 65 & 8.41 & 29\\
Close pairs & 801 & 22 & $-1.05$ & 0.02 & $-0.24$ to 0.17 & 63 & 0.77 & 33\\
\midrule All pairs & 1,750 & 28 & $-2.51$ & 0.12 & $-0.50$ to 0.45 & 63 & 1.97 & 32\\
\bottomrule
\end{tabular}
\note{The share is that of all positions of the group in percent. A position without an exit signal by the close of day 40 could be closed at the next close, on day 41. The change compares this result with that of holding the position until its actual exit. Both are measured in percent of the amount invested, before costs, because the costs of closing are the same. Gains is the share of positions with a positive change in percent. The further decline is the average of the largest loss after day 41. Each pair has the same weight. The broad pairs of traditional funds include the test pairs. Sixteen positions were still open at the end of the sample and are valued on the last day.}
\end{table}

The longer holding period did not improve the average result (Table~\ref{tab:waiting}). In the eleven test pairs the open positions had lost 2.53\% on average by day 41. Until their exit 65\% of them improved, by 1.2\% on average, and the others lost another 2.4\%. The average change was $-0.05$\%. During this time the capital was committed for another 30 trading days, and the value of a position fell by up to 2.2\% on average below that of day 41. Treasury bills earned 0.16\% over the same days. The other groups show the same pattern, and every interval contains zero. The share of positions that improve is again a poor measure of success.

\section{Market stress and the size of positions}\label{sec:stress}
\subsection{Stress and temporary losses}\label{sec:losses}\label{sec:states}
Market stress is a state of high volatility, in which prices move by unusually large amounts. It cannot be observed directly and has to be estimated. We use a Markov-switching autoregression, a statistical model in which daily returns alternate between a calm and a volatile state \citep{hamilton}. Models of this kind also serve to allocate assets across market states \citep{vermaregime}. Each January the model is estimated on the returns of the sector fund over the two preceding calendar years. At every close of the following year it gives the probability that the sector is in its calm state. A sector is called calm when this probability exceeds 60\% and stressed otherwise. Thresholds between 30\% and 90\% lead to similar results (Appendix~B.5.7). A second model of the same form, estimated on the S\&P 500 fund SPY, measures stress in the whole stock market and is used for the pairs of other types.

In the test pairs the average loss within 20 trading days was 1.28\% when the sector was calm on the signal day and 1.68\% when it was stressed. For a position of \$1 million, these losses correspond to about \$12,800 and \$16,800. The loss was larger under stress in ten of the eleven pairs, and fewer than 4\% of the shifted calendars give a difference as large ($p=0.04$). This evidence is moderate, because it depends on a small number of positions. When losses after the closing of the gap are excluded, the averages are 1.26\% and 1.56\%, and the difference is no longer significant ($p=0.10$). Table~\ref{tab:main} contains the results of every pair.

The share of profitable trades does not reveal this risk, because it was 64\% in both states. The average result after costs was $-0.09$\% for trades that began in a calm sector and $-0.54$\% for those that began under stress. Losses of more than 2\% occurred in 14\% and 21\% of the trades (Table~\ref{tab:report}). The difference between the average results describes this sample and is not significant when every pair has the same weight ($p=0.11$).

In the larger sample the broad pairs of bonds, currencies and real estate also lost more when the stock market was stressed. No reliable difference appears in commodities, crypto-assets and themes (Table~B57). Larger losses are to be expected, because stress is defined by high volatility. The more important question is whether a higher recovery compensates the investor for this additional risk.

\subsection{Stress and recovery}\label{sec:convergence}\label{sec:chance}\label{sec:stresstypes}
The original pair suggested that stress identifies the gaps that remain open. Of its gaps that opened in a calm sector, 65\% closed within 40 trading days, compared with 20\% of those that opened under stress. The test pairs do not confirm this relationship. On average 45\% of the gaps closed in calm conditions and 44\% under stress, and the 95\% interval of the difference extends from $-8$ to 6 points. The average recovery, which was 8\% in a calm sector and $-4$\% in a stressed one, does not differ reliably either ($p=0.30$).

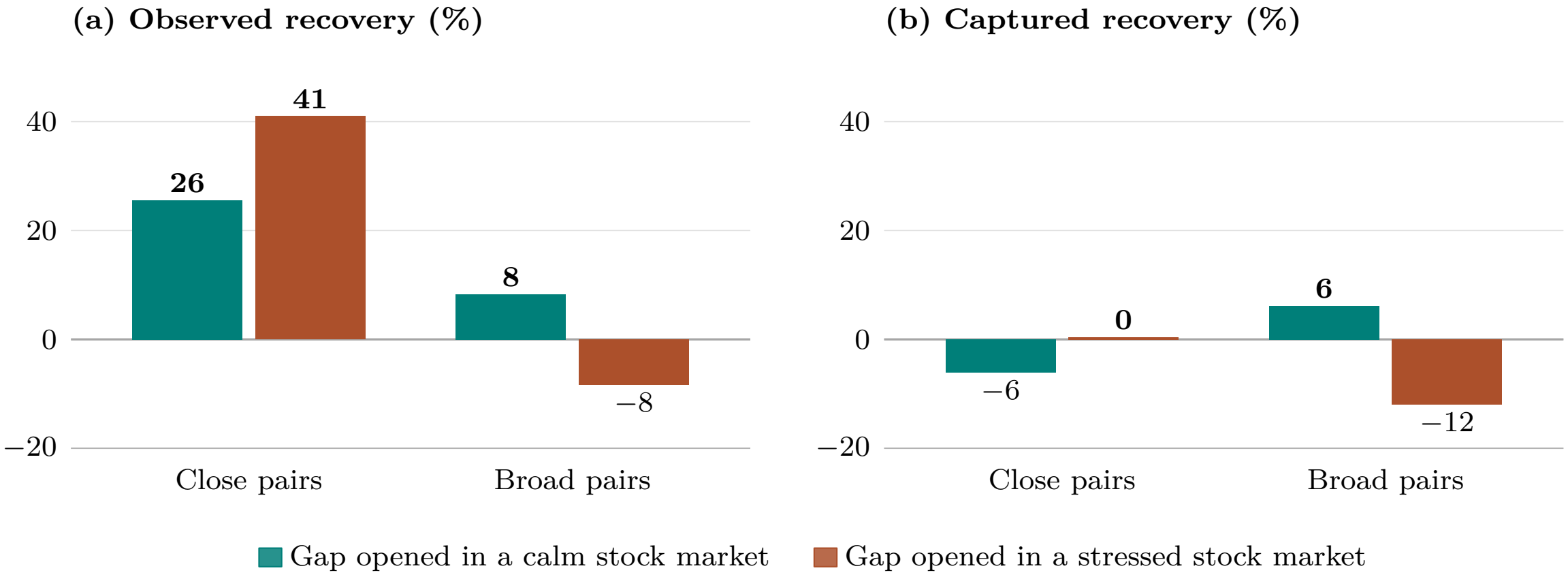
\begin{figure}[!htb]\centering
\begin{tikzpicture}
\begin{groupplot}[group style={group size=2 by 1, horizontal sep=1.3cm}, paper, width=6.6cm, height=3.7cm, title style={font=\scriptsize\bfseries}, xmin=-0.55, xmax=1.55, ymin=-20, ymax=50, ytick={-20,0,20,40}, xtick={0,1}, xticklabels={Close pairs,Broad pairs}, xtick style={draw=none}, clip=false]
\nextgroupplot[title={(a) Observed recovery (\%)}]
\draw[gray!70, line width=.6pt] (axis cs:-0.55,0) -- (axis cs:1.55,0);
\fill[tealblue] (axis cs:-0.36,0) rectangle (axis cs:-0.02,25.56);
\node[font=\scriptsize\bfseries, anchor=south, inner sep=2pt] at (axis cs:-0.19,25.56) {26};
\fill[burnt] (axis cs:0.02,0) rectangle (axis cs:0.36,40.98);
\node[font=\scriptsize\bfseries, anchor=south, inner sep=2pt] at (axis cs:0.19,40.98) {41};
\fill[tealblue] (axis cs:0.64,0) rectangle (axis cs:0.98,8.29);
\node[font=\scriptsize\bfseries, anchor=south, inner sep=2pt] at (axis cs:0.81,8.29) {8};
\fill[burnt] (axis cs:1.02,0) rectangle (axis cs:1.36,-8.31);
\node[font=\scriptsize\bfseries, anchor=north, inner sep=2pt] at (axis cs:1.19,-8.31) {$-8$};
\nextgroupplot[title={(b) Captured recovery (\%)}, legend style={at={(-0.10,-0.22)}, anchor=north, legend columns=2, /tikz/every even column/.append style={column sep=10pt}}, legend image code/.code={\fill (0cm,-0.08cm) rectangle (0.22cm,0.10cm);}]
\draw[gray!70, line width=.6pt] (axis cs:-0.55,0) -- (axis cs:1.55,0);
\fill[tealblue] (axis cs:-0.36,0) rectangle (axis cs:-0.02,-6.05);
\node[font=\scriptsize\bfseries, anchor=north, inner sep=2pt] at (axis cs:-0.19,-6.05) {$-6$};
\fill[burnt] (axis cs:0.02,0) rectangle (axis cs:0.36,0.40);
\node[font=\scriptsize\bfseries, anchor=south, inner sep=2pt] at (axis cs:0.19,0.40) {0};
\fill[tealblue] (axis cs:0.64,0) rectangle (axis cs:0.98,6.17);
\node[font=\scriptsize\bfseries, anchor=south, inner sep=2pt] at (axis cs:0.81,6.17) {6};
\fill[burnt] (axis cs:1.02,0) rectangle (axis cs:1.36,-11.95);
\node[font=\scriptsize\bfseries, anchor=north, inner sep=2pt] at (axis cs:1.19,-11.95) {$-12$};
\addlegendimage{tealblue} \addlegendentry{Gap opened in a calm stock market} \addlegendimage{burnt} \addlegendentry{Gap opened in a stressed stock market}
\end{groupplot}
\end{tikzpicture}
\caption{Stress and recovery in 52 close and 45 broad pairs, July 2008 to December 2026. The pairs have at least three closed trades in each state of the stock market, and each has the same weight. Panel (a) shows the movement of prices from the signal to the exit signal, and panel (b) the part that a position receives between its opening and its closing.}\label{fig:opposite}
\end{figure}

The larger sample leads to a different result (Figure~\ref{fig:opposite}). Between two funds for the same segment, the observed recovery was 26\% for gaps that opened in a calm stock market and 41\% for those that opened under stress ($p=0.08$). Between a broad fund and one of its parts it was 8\% and $-8$\% ($p=0.04$). The two changes differ by 32 points ($p=0.001$).

The captured recovery leads to another conclusion. In close pairs the position received $-6$\% of the gap in a calm market and 0\% under stress. Stress raised the recovery that can be observed, but the additional part did not reach the investor. In broad pairs the captured recovery fell from 6\% to $-12$\% ($p=0.02$). Stress raised the temporary losses in several types of funds, and in neither group did the captured recovery increase reliably.

The origin of the gaps offers a possible explanation. Forced sales may push the prices of similar funds apart for a short time, as in the bond funds that traded at large discounts in March 2020 \citep{haddad}. News may change the value of one part of a market permanently. We observe neither the orders of investors nor forced transactions, so these explanations are not tested. The comparison was also formulated after the results by type were known. The difference between the two groups has the same sign for other definitions of a calm market, but it is not significant with a threshold of 90\% (Table~B56). The result requires confirmation with other data.

\subsection{Position size and recent volatility}\label{sec:sizing}\label{sec:information}\label{sec:performance}
If stress mainly changes the scale of all movements, a direct measure of this scale should contain the same information. The standard deviation of the daily changes in the gap over the last 20 trading days is such a measure, and we call it the recent volatility of the gap. It was a more accurate forecast of the temporary loss than the stress probabilities in all eleven test pairs. When the stress probabilities were added to it, the forecast error on signal days rose by 5.0\% on average (Table~\ref{tab:info}). In the larger sample the recent volatility was more closely related to the loss than the probability of stress in 84 of 100 pairs.

This result suggests a simple rule for the size of a position. A trade receives the share
\begin{equation}
w=\min\Bigl(1,\ \frac{\sigma_{\mathrm{usual}}}{\sigma_{20}}\Bigr)\label{eq:size}
\end{equation}
of the account, where $\sigma_{20}$ is the recent volatility of the gap over 20 trading days and $\sigma_{\mathrm{usual}}$ is the median of this volatility in the two preceding calendar years. If the recent volatility is twice its usual value, for example, the position has half the full size. The size is fixed when the trade begins, and the rule requires only the prices of the two assets. For trades that began under stress it reduced the average loss within 40 trading days from 2.5\% to 1.8\%, and for the others from 1.8\% to 1.6\%. The difference between the two states is no longer significant ($p=0.28$).

Smaller positions reduce the risk of any strategy. To separate this effect from the information in the volatility, Table~\ref{tab:portfolios} compares four portfolios of the eleven test pairs. The first trades every unusual gap at full size. The second uses the stress signals, which exclude new trades in a stressed sector and reduce their size in a stressed stock market. The third applies the volatility rule, and the fourth trades every gap at the same reduced size. This constant size gives the same average exposure as the volatility rule and uses no information about risk.

\begin{table}[!htb]\centering\footnotesize
\caption{Four portfolios of the eleven test pairs after costs, July 2008 to December 2026}\label{tab:portfolios}
\setlength{\tabcolsep}{9pt}
\begin{tabular}{@{}lrrrr@{}}\toprule
 & Full & Stress & Volatility & Constant\\
 & size & signals & rule & size\\\midrule
Return a year (\%) & $-0.9$ & $-0.5$ & $-0.9$ & $-0.8$\\
Volatility a year (\%) & 2.5 & 2.0 & 2.0 & 2.2\\
Sharpe ratio & $-0.35$ & $-0.25$ & $-0.45$ & $-0.35$\\
Maximum drawdown (\%) & 18.4 & 12.1 & 17.8 & 16.1\\
Expected shortfall, 20 days (\%) & 1.8 & 1.3 & 1.3 & 1.6\\
Worst calendar year (\%) & $-3.5$ & $-2.8$ & $-3.1$ & $-3.0$\\
Average exposure (\% of capital) & 57 & 44 & 49 & 49\\
Turnover a year (times the capital) & 8.6 & 6.6 & 7.4 & 7.5\\\bottomrule
\end{tabular}
\note{The portfolio divides its capital equally among the eleven test pairs. Full size and stress signals are the strategies without and with stress signals. The volatility rule follows Equation~\eqref{eq:size}. The constant size is 86\% of the capital for every trade, which gives the same average exposure as the volatility rule. The maximum drawdown is the largest decline from a previous peak. The expected shortfall is the average of the worst 2.5\% of all returns over 20 trading days. Turnover counts dollars bought and sold for both assets. Cash earns no interest, and all positions are closed at the end of the year.}
\end{table}

The volatility rule reduces short-term risk. The volatility of the portfolio falls from 2.5\% to 2.0\% a year, and the average of its worst returns over 20 trading days from 1.8\% to 1.3\%. With the same average exposure, the constant size reaches only 2.2\% and 1.6\%. The recent volatility contains information about risk that a smaller position alone does not use. However, the maximum drawdown, which is the largest decline from a previous peak, was larger than with the constant size, at 17.8\% compared with 16.1\%. This decline developed slowly between 2008 and 2025, and a rule that responds to the volatility of the last 20 trading days did not prevent it.

The rule does not improve the return per unit of risk. It reduces positions after volatile days, but the trades that began on these days were not worse than the others. At full size they lost 0.16\% on average after costs, compared with 0.37\% for the other trades. The Sharpe ratio of the rule is 0.09 lower than that of the constant size, with a 95\% interval of the difference from $-0.19$ to $-0.005$. A lower volatility makes the ratio of a negative return more negative, but the return itself was also lower ($-0.92$\% a year compared with $-0.78$\%). With the stress signals the Sharpe ratio is 0.11 higher than with a constant size of the same average exposure, but the interval extends from $-0.13$ to 0.36. Information about the size of later movements did not lead to a higher return. All portfolios incurred losses after costs, and the table does not support an investment in any of them.

The evidence for the stress signals is weak. In the original pair they raised the total return from 12.9\% to 28.8\%, but four of 35 decisions explain the difference. In the test pairs the average gain in the Sharpe ratio was 0.03, with a 95\% interval from $-0.05$ to 0.12. More than half of the improvement in the return remained when the signals were moved to other dates (Figure~\ref{fig:moved}). A long search can also produce such a gain by chance. We examined 158 hypothetical accounts with different versions of the strategy on the prices of the original pair. The reality check of \citet{white2000} and the test of \citet{hansen2005} estimate how often the best of so many accounts would perform this well without a genuine advantage. The $p$-values are 0.44 and 0.12 and do not support such an advantage (Appendices~B.8 to~B.10).

\section{Implementation and limitations}\label{sec:implications}
\subsection{Four tests for a strategy that relies on mean reversion}\label{sec:fourtests}
The results lead to four tests that an investment committee or a research team can apply in the order of Table~\ref{tab:tests}. A strategy has to pass all four, and each test can be applied to an existing trading record.

\begin{table}[!htb]\centering\footnotesize
\caption{Four tests for a strategy that relies on mean reversion}\label{tab:tests}
\setlength{\tabcolsep}{5pt}\renewcommand{\arraystretch}{1.08}
\begin{tabular}{@{}>{\raggedright\arraybackslash}p{2.55cm}>{\raggedright\arraybackslash}p{3.75cm}>{\raggedright\arraybackslash}p{4.75cm}>{\raggedright\arraybackslash}p{4.3cm}@{}}\toprule
Test & Question & Measurement & Result for the 103 pairs\\\midrule
1. Economic relationship & What would bring the two prices together? & Holdings, index and fees of both assets, and the possibility to replace one by the other & Requires judgment. In 57 pairs both funds represent the same segment\\
2. Statistical recovery & Do prices return more than chance implies? & Average recovery, compared with the range of chance of the same pair & Seventeen pairs pass, and about three would by chance\\
3. Executable recovery & Does an investor receive the movement? & Recovery between the prices of the opening and of the closing & Sixteen of the seventeen gain before costs, 2.7 basis points on average\\
4. Economic profit & Is the movement larger than the cost? & Average result after the costs of the investor, and the break-even cost & At 10 basis points none of the seventeen passes, at 5 one and at 2 three\\\bottomrule
\end{tabular}
\end{table}

The first test is economic and examines what would bring the two prices together. For funds that hold the same assets the answer is clear, because one fund can replace the other. In the pairs examined here a common sector, theme or commodity was not sufficient. The second test compares the average recovery of the closed trades with the range of chance for the pair. It requires the gap and its moving average on the signal day, the gap on the day of the exit signal, and the daily movements in between, from which the range is calculated. The third test repeats the calculation with the prices at which the position was opened and closed. The fourth compares the average result with the costs of the investor who intends to trade. The share of profitable trades is not among the tests, because it is informative only in comparison with random movements under the same exit rule.

Two funds for the financial sector (XLF and IYF) illustrate how the tests lead to a decision. Among the pairs with a recovery beyond chance, this is the only one with a profit at a cost of 5 basis points. \emph{First}, both funds hold U.S. financial companies, but they follow different indexes. One is a close substitute for the other, although not a perfect one. \emph{Second}, prices covered 55\% of the gap on average in 89 closed trades, and the range of chance ends at 35\%. \emph{Third}, the positions received 33\%, or 17 basis points per trade. \emph{Fourth}, the break-even cost, at which the average trade earns neither a profit nor a loss, is 8.4 basis points per dollar traded. An investor with costs of 5 basis points gained 0.07\% per trade, and one with costs of 10 lost 0.03\%. The pair produced about five trades a year, so the first investor gained about 0.3\% of the amount invested a year, before financing and the fees for borrowed shares. The 95\% interval of the average result per trade at this cost extends from $-0.05$\% to 0.19\%. The tests admit this pair only for an investor with very low costs, and even this decision rests on an uncertain estimate.

\subsection{Risk management and pre-trade analysis}\label{sec:report}
Three recommendations follow from the evidence on stress. First, stress is a reason to prepare for larger losses, but it is not a reason to expect a higher profit. Second, the recent volatility of the gap indicates the size of temporary losses, and a model of market states did not improve on it. The size of a position also depends on the investor's tolerance for losses, the available capital and the other positions in the portfolio \citep{vermabarkam}. Third, a trading signal should be compared with the same signal moved to other dates. This comparison separates the information in the signal from the effect of lower exposure.

A spreadsheet and a computer program accompany this paper. They convert the daily prices of any two assets into a pre-trade report, with the record of the test pairs as a comparison (Table~\ref{tab:report}). Because the report describes the past, a decision to trade also requires information about the cause of the gap, such as news about the companies. If the two amounts of a hedge are very unequal, as in bonds of different maturities, the prices should first be adjusted for the interest on Treasury bills (Appendix~B.18).

\subsection{Limitations}
The study has five limitations. First, the main findings are exploratory. The recovery ratio, the comparison with random movements, the 92 additional pairs, the comparison of trading costs and the test of a longer holding period were added after the first results were known. The findings require confirmation with other data. Second, the pairs are not independent. Many of them share a fund or a sector, funds that were closed are missing, and the evidence for crypto-assets covers only a few years. Third, the results depend on daily closing prices from one source and on one cost for every type of fund. Conclusions may differ for individual stocks, for rules that trade within the day and for investors who can trade at the prices of the signal. Fourth, stress is measured from volatility alone, without credit spreads, funding costs or news. Fifth, all returns are hypothetical, and no capital was invested.

\section{Conclusion}\label{sec:conclusion}
This paper examined how much of a recovery an investor can retain after delayed execution and trading costs. In the pairs examined here, very little of the recovery remained.

The closing of a trade provides little information about the recovery of prices. In the eleven equity pairs 64\% of the trades earned a profit after costs, almost the same share as for random movements. The profitable trades gained 1.3\% on average and the others lost 3.0\%, so the average trade lost 0.23\%. Prices had covered only 2\% of the original gap.

Recoveries beyond chance did occur, in seventeen of 103 pairs, and they were far more frequent than random movements imply. In these pairs prices covered 87\% of the gap between the signals. Positions that were opened and closed one day later received 11\%, and the average gain before costs fell from 13.6 to 2.7 basis points. Sixteen of the pairs earned a profit without costs, six at a cost of one basis point per dollar traded and none at ten. A longer holding period did not change this result. Most positions that were still open after 40 trading days improved until their exit signal, but the average change was close to zero.

The findings differ by type of fund. Prices returned completely between two funds for the same stock index, for stored gold or silver, and for the same coin when their fees were equal. They returned in part between two funds for the same segment of bonds (53\%), the same equity sector (35\%) or real estate (28\%). Among the traditional funds, a basket of currencies and its parts came closest to a profit after costs. Thematic funds, commodity funds with futures contracts, and most broad funds and their parts showed no reliable return. In no type did a position in two similar funds receive more than 9\% of the gap on average, and in no type did it earn a profit after costs.

Before capital is committed, an investor should examine why the two prices should converge, whether they do so more than chance implies, how much of the movement a position receives at prices that are available for trading, and what remains after costs. The recent volatility of the gap indicates the size of temporary losses, and market stress raises them. Neither helped to earn a reliably higher return. The findings are exploratory and require confirmation with other data. They show that a test of mean reversion is only the first step in the evaluation of a strategy. The result for an investor depends on how much of the recovery is left when the position is opened, and on whether this part exceeds the cost of trading.

\FloatBarrier
{\small\setlength{\bibsep}{0.6pt plus 1pt}}

\clearpage
\appendix
\makeatletter
\def\@seccntformat#1{\@ifundefined{#1@cntformat}{\csname the#1\endcsname\quad}{\csname #1@cntformat\endcsname}}
\def\section@cntformat{Appendix~\thesection\quad}
\makeatother
\newcommand{\newappendix}[1]{\setcounter{table}{0}\setcounter{figure}{0}\setcounter{equation}{0}%
  \renewcommand{\thetable}{#1\arabic{table}}\renewcommand{\thefigure}{#1\arabic{figure}}\renewcommand{\theequation}{#1\arabic{equation}}%
  \renewcommand{\theHtable}{#1.\arabic{table}}\renewcommand{\theHfigure}{#1.\arabic{figure}}\renewcommand{\theHequation}{#1.\arabic{equation}}}
\newappendix{A}
\section{Detailed results for the equity pairs}\label{app:details}
\subsection{Results of every pair}
Table~\ref{tab:pairs} lists the twelve pairs, and Table~\ref{tab:main} contains the measures that were fixed in advance. The rules produce 895 trade opportunities between July 2008 and December 2026, of which 823 belong to the test pairs. We follow each of them with a hypothetical position at full size, whether or not a strategy would have taken it. The outcome of a few late opportunities is not yet known. The loss within 20 trading days is available for 820 of the 823 opportunities, and the closing within 40 trading days for 819. Four financial industry funds followed a different index until October 2011 \citep{ssga}.

\begin{table}[!htb]\centering\footnotesize
\caption{The twelve pairs}\label{tab:pairs}
\setlength{\tabcolsep}{5.4pt}
\begin{tabular}{@{}llrrr@{\hspace{4pt}}}\toprule
 & & Hedge & \multicolumn{2}{c}{Trade opportunities}\\\cmidrule(l){4-5}
Sector fund & Industry fund & slope & Calm & Stressed\\\midrule
\multicolumn{5}{@{}l}{\emph{Original pair, which suggested the hypotheses}}\\
\quad Energy (XLE) & Oil and gas exploration and production (XOP) & 1.30 & 52 & 20\\
\multicolumn{5}{@{}l}{\emph{Test pairs, which follow from the rule}}\\
\quad Energy (XLE) & Oil and gas equipment and services (XES) & 1.32 & 46 & 24\\
\quad Materials (XLB) & Metals and mining (XME) & 1.28 & 49 & 20\\
\quad Financials (XLF) & Banks (KBE) & 1.13 & 48 & 29\\
\quad Financials (XLF) & Regional banks (KRE) & 1.10 & 49 & 33\rlap{$^{a}$}\\
\quad Financials (XLF) & Insurance companies (KIE) & 0.81 & 55 & 26\\
\quad Financials (XLF) & Capital markets (KCE) & 0.99 & 54 & 17\\
\quad Health care (XLV) & Biotechnology (XBI) & 1.30 & 53 & 27\\
\quad Health care (XLV) & Pharmaceuticals (XPH) & 1.04 & 45 & 25\\
\quad Technology (XLK) & Semiconductors (XSD) & 1.20 & 49\rlap{$^{a}$} & 31\\
\quad Consumer discretionary (XLY) & Homebuilders (XHB) & 1.11 & 48\rlap{$^{a}$} & 20\\
\quad Consumer discretionary (XLY) & Retail (XRT) & 1.00 & 51\rlap{$^{a}$} & 24\\
\midrule\quad All test pairs & & & 547 & 276\\\bottomrule
\end{tabular}
\note{The ticker of each fund is given in parentheses. The hedge slope is the average change of the industry fund, in percent, on days when the sector fund changes by 1\%. The last two columns count the opportunities from July 2008 to December 2026 by the state of the sector on the signal day. $^{a}$~One of these began in November or December 2026, and its closing within 40 trading days is not yet known. Table~\ref{tab:main} uses the others.}
\end{table}

\begin{table}[!htb]\centering\footnotesize
\caption{Results of the twelve pairs, July 2008 to December 2026}\label{tab:main}
\setlength{\tabcolsep}{3.6pt}
\begin{tabular}{@{}lrrrrrrrrr@{}}\toprule
 & \multicolumn{2}{c}{Loss within} & \multicolumn{2}{c}{Loss until closing} & \multicolumn{3}{c}{Gaps closed} & \multicolumn{2}{c}{Sharpe ratio of}\\
 & \multicolumn{2}{c}{20 days (\%)} & \multicolumn{2}{c}{or day 20 (\%)} & \multicolumn{3}{c}{within 40 days (\%)} & \multicolumn{2}{c}{the strategy}\\\cmidrule(lr){2-3}\cmidrule(lr){4-5}\cmidrule(lr){6-8}\cmidrule(l){9-10}
 & Calm & Stressed & Calm & Stressed & Calm & Stressed & By & Without & With\\
 & sector & sector & sector & sector & sector & sector & chance & signals & signals\\\midrule
\multicolumn{10}{@{}l}{\emph{Original pair}}\\
\quad Oil producers (XOP) & 0.72 & 1.29 & 0.70 & 1.29 & 65 & 20 & 46 & 0.16 & 0.45\\
\multicolumn{10}{@{}l}{\emph{Test pairs}}\\
\quad Oil services (XES) & 1.24 & 1.95 & 1.24 & 1.69 & 35 & 50 & 44 & $-0.19$ & $-0.21$\\
\quad Metals and mining (XME) & 2.10 & 2.41 & 2.09 & 2.12 & 43 & 55 & 47 & $-0.38$ & $-0.34$\\
\quad Banks (KBE) & 0.97 & 1.20 & 0.96 & 1.08 & 48 & 45 & 43 & $-0.05$ & $-0.09$\\
\quad Regional banks (KRE) & 1.11 & 1.28 & 1.07 & 1.28 & 51 & 47 & 44 & $-0.27$ & 0.09\\
\quad Insurance (KIE) & 0.64 & 1.59 & 0.64 & 1.59 & 53 & 38 & 42 & 0.15 & 0.15\\
\quad Capital markets (KCE) & 1.06 & 1.11 & 1.06 & 1.11 & 39 & 59 & 43 & $-0.26$ & $-0.34$\\
\quad Biotechnology (XBI) & 1.90 & 1.89 & 1.84 & 1.65 & 42 & 41 & 45 & 0.08 & 0.06\\
\quad Pharmaceuticals (XPH) & 1.34 & 1.64 & 1.31 & 1.64 & 31 & 36 & 43 & $-0.15$ & $-0.14$\\
\quad Semiconductors (XSD) & 1.11 & 1.95 & 1.06 & 1.71 & 54 & 32 & 44 & 0.19 & 0.20\\
\quad Homebuilders (XHB) & 1.48 & 2.16 & 1.48 & 2.15 & 49 & 45 & 45 & $-0.24$ & $-0.22$\\
\quad Retail (XRT) & 1.08 & 1.28 & 1.08 & 1.14 & 50 & 38 & 46 & $-0.24$ & $-0.19$\\
\midrule\quad\textbf{Average of the test pairs} & 1.28 & 1.68 & 1.26 & 1.56 & 45 & 44 & 44 & $-0.12$ & $-0.09$\\
\quad Difference & \multicolumn{2}{c}{0.40} & \multicolumn{2}{c}{0.30} & \multicolumn{2}{c}{$-1$} & & \multicolumn{2}{c}{0.03}\\
\quad 95\% interval & \multicolumn{2}{c}{0.00 to 0.82} & \multicolumn{2}{c}{$-0.08$ to 0.71} & \multicolumn{2}{c}{$-8$ to 6} & & \multicolumn{2}{c}{$-0.05$ to 0.12}\\
\quad $p$-value & \multicolumn{2}{c}{0.04} & \multicolumn{2}{c}{0.10} & \multicolumn{2}{c}{0.84} & & \multicolumn{2}{c}{0.30}\\
\quad Pairs with the same sign & \multicolumn{2}{c}{10 of 11} & \multicolumn{2}{c}{10 of 11} & \multicolumn{2}{c}{7 of 11} & & \multicolumn{2}{c}{7 of 11}\\
\bottomrule
\end{tabular}
\note{Each industry fund is paired with the fund of its sector (Table~\ref{tab:pairs}). Calm and stressed refer to the sector on the signal day. The differences are stressed minus calm, and with minus without signals. By chance is the closing rate if the direction of every daily movement is random. The $p$-values are shares of shifted calendars, one-sided for the Sharpe ratio and two-sided for the other columns. The intervals resample the calendar years. The two procedures differ, so an interval can reach zero although the $p$-value is below 0.05.}
\end{table}

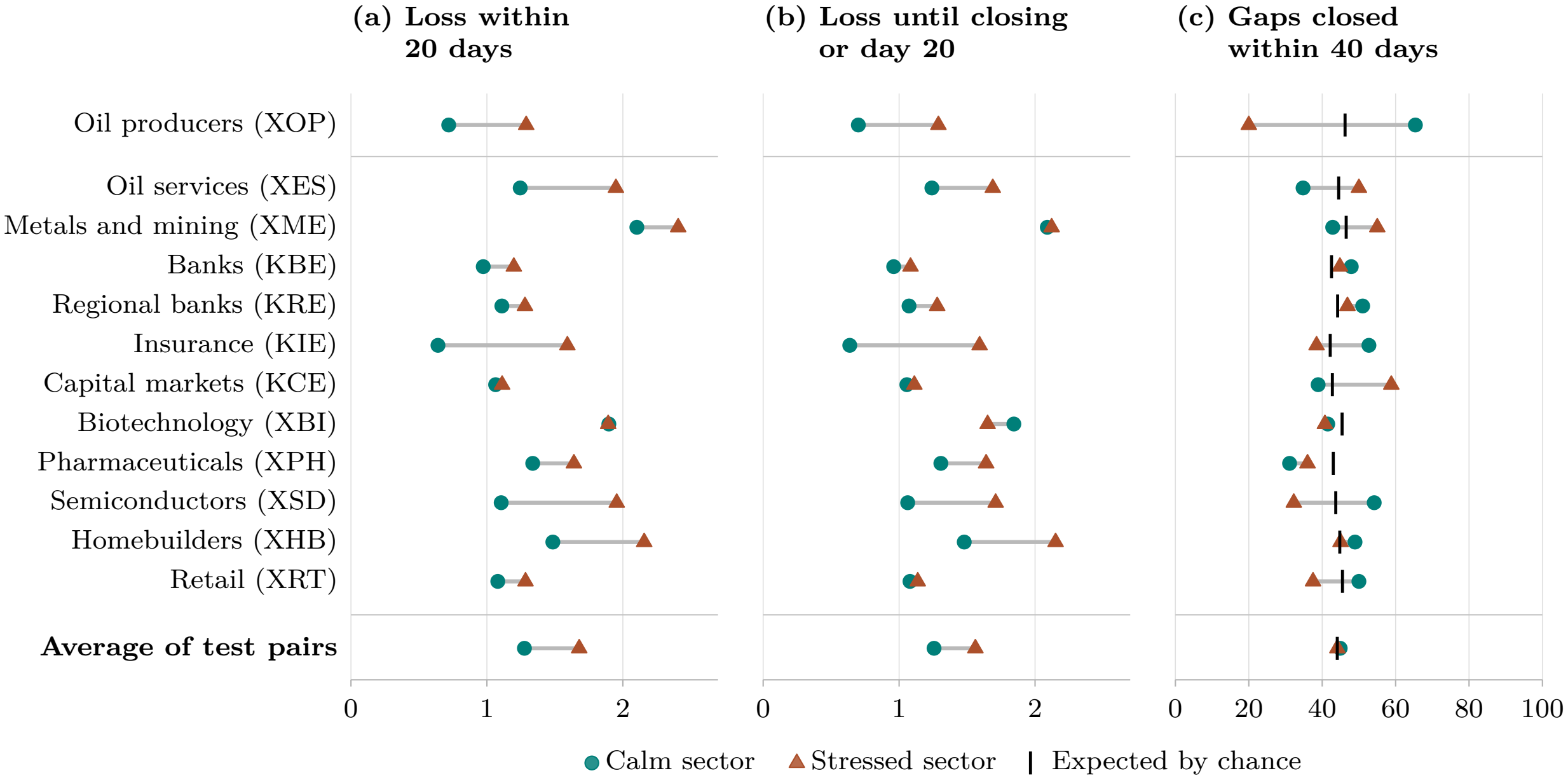
\begin{figure}[!htb]\centering
\begin{tikzpicture}
\begin{groupplot}[group style={group size=3 by 1, horizontal sep=0.47cm}, paper, ymajorgrids=false, xmajorgrids, width=3.82cm, height=6.1cm, ymin=0.2, ymax=15.1, y dir=reverse, ytick={1,2.6,3.6,4.6,5.6,6.6,7.6,8.6,9.6,10.6,11.6,12.6,14.3}, title style={font=\scriptsize\bfseries, align=left}]
\nextgroupplot[title={(a) Loss within\\\phantom{(a) }20 days}, xmin=0, xmax=2.7, xtick={0,1,2}, yticklabels={{Oil producers (XOP)},{Oil services (XES)},{Metals and mining (XME)},{Banks (KBE)},{Regional banks (KRE)},{Insurance (KIE)},{Capital markets (KCE)},{Biotechnology (XBI)},{Pharmaceuticals (XPH)},{Semiconductors (XSD)},{Homebuilders (XHB)},{Retail (XRT)},{\textbf{Average of test pairs}}}]
\draw[gray!45, line width=.4pt] (axis cs:0,1.8) -- (axis cs:2.7,1.8);
\draw[gray!45, line width=.4pt] (axis cs:0,13.45) -- (axis cs:2.7,13.45);
\draw[gray!55, line width=1.2pt] (axis cs:0.719,1) -- (axis cs:1.289,1);
\draw[gray!55, line width=1.2pt] (axis cs:1.245,2.6) -- (axis cs:1.949,2.6);
\draw[gray!55, line width=1.2pt] (axis cs:2.103,3.6) -- (axis cs:2.407,3.6);
\draw[gray!55, line width=1.2pt] (axis cs:0.973,4.6) -- (axis cs:1.198,4.6);
\draw[gray!55, line width=1.2pt] (axis cs:1.110,5.6) -- (axis cs:1.280,5.6);
\draw[gray!55, line width=1.2pt] (axis cs:0.640,6.6) -- (axis cs:1.592,6.6);
\draw[gray!55, line width=1.2pt] (axis cs:1.064,7.6) -- (axis cs:1.112,7.6);
\draw[gray!55, line width=1.2pt] (axis cs:1.897,8.6) -- (axis cs:1.892,8.6);
\draw[gray!55, line width=1.2pt] (axis cs:1.337,9.6) -- (axis cs:1.640,9.6);
\draw[gray!55, line width=1.2pt] (axis cs:1.105,10.6) -- (axis cs:1.955,10.6);
\draw[gray!55, line width=1.2pt] (axis cs:1.485,11.6) -- (axis cs:2.157,11.6);
\draw[gray!55, line width=1.2pt] (axis cs:1.080,12.6) -- (axis cs:1.284,12.6);
\draw[gray!55, line width=1.2pt] (axis cs:1.276,14.3) -- (axis cs:1.679,14.3);
\addplot[only marks, mark=*, mark size=2.0pt, tealblue] coordinates {(0.719,1) (1.245,2.6) (2.103,3.6) (0.973,4.6) (1.110,5.6) (0.640,6.6) (1.064,7.6) (1.897,8.6) (1.337,9.6) (1.105,10.6) (1.485,11.6) (1.080,12.6) (1.276,14.3)};
\addplot[only marks, mark=triangle*, mark size=2.6pt, burnt] coordinates {(1.289,1) (1.949,2.6) (2.407,3.6) (1.198,4.6) (1.280,5.6) (1.592,6.6) (1.112,7.6) (1.892,8.6) (1.640,9.6) (1.955,10.6) (2.157,11.6) (1.284,12.6) (1.679,14.3)};
\nextgroupplot[title={(b) Loss until closing\\\phantom{(b) }or day 20}, xmin=0, xmax=2.7, xtick={0,1,2}, yticklabels={}, legend style={at={(0.5,-0.10)}, anchor=north, legend columns=3, /tikz/every even column/.append style={column sep=8pt}}]
\draw[gray!45, line width=.4pt] (axis cs:0,1.8) -- (axis cs:2.7,1.8);
\draw[gray!45, line width=.4pt] (axis cs:0,13.45) -- (axis cs:2.7,13.45);
\draw[gray!55, line width=1.2pt] (axis cs:0.700,1) -- (axis cs:1.289,1);
\draw[gray!55, line width=1.2pt] (axis cs:1.241,2.6) -- (axis cs:1.689,2.6);
\draw[gray!55, line width=1.2pt] (axis cs:2.090,3.6) -- (axis cs:2.122,3.6);
\draw[gray!55, line width=1.2pt] (axis cs:0.960,4.6) -- (axis cs:1.084,4.6);
\draw[gray!55, line width=1.2pt] (axis cs:1.073,5.6) -- (axis cs:1.280,5.6);
\draw[gray!55, line width=1.2pt] (axis cs:0.637,6.6) -- (axis cs:1.592,6.6);
\draw[gray!55, line width=1.2pt] (axis cs:1.057,7.6) -- (axis cs:1.112,7.6);
\draw[gray!55, line width=1.2pt] (axis cs:1.844,8.6) -- (axis cs:1.651,8.6);
\draw[gray!55, line width=1.2pt] (axis cs:1.307,9.6) -- (axis cs:1.640,9.6);
\draw[gray!55, line width=1.2pt] (axis cs:1.063,10.6) -- (axis cs:1.710,10.6);
\draw[gray!55, line width=1.2pt] (axis cs:1.479,11.6) -- (axis cs:2.151,11.6);
\draw[gray!55, line width=1.2pt] (axis cs:1.080,12.6) -- (axis cs:1.137,12.6);
\draw[gray!55, line width=1.2pt] (axis cs:1.257,14.3) -- (axis cs:1.561,14.3);
\addplot[only marks, mark=*, mark size=2.0pt, tealblue] coordinates {(0.700,1) (1.241,2.6) (2.090,3.6) (0.960,4.6) (1.073,5.6) (0.637,6.6) (1.057,7.6) (1.844,8.6) (1.307,9.6) (1.063,10.6) (1.479,11.6) (1.080,12.6) (1.257,14.3)}; \addlegendentry{Calm sector}
\addplot[only marks, mark=triangle*, mark size=2.6pt, burnt] coordinates {(1.289,1) (1.689,2.6) (2.122,3.6) (1.084,4.6) (1.280,5.6) (1.592,6.6) (1.112,7.6) (1.651,8.6) (1.640,9.6) (1.710,10.6) (2.151,11.6) (1.137,12.6) (1.561,14.3)}; \addlegendentry{Stressed sector}
\addlegendimage{only marks, mark=|, mark size=3.4pt, black, line width=.9pt}\addlegendentry{\enspace Expected by chance}
\nextgroupplot[title={(c) Gaps closed\\\phantom{(c) }within 40 days}, xmin=0, xmax=100, xtick={0,20,40,60,80,100}, yticklabels={}]
\draw[gray!45, line width=.4pt] (axis cs:0,1.8) -- (axis cs:100,1.8);
\draw[gray!45, line width=.4pt] (axis cs:0,13.45) -- (axis cs:100,13.45);
\draw[gray!55, line width=1.2pt] (axis cs:65.385,1) -- (axis cs:20.000,1);
\draw[gray!55, line width=1.2pt] (axis cs:34.783,2.6) -- (axis cs:50.000,2.6);
\draw[gray!55, line width=1.2pt] (axis cs:42.857,3.6) -- (axis cs:55.000,3.6);
\draw[gray!55, line width=1.2pt] (axis cs:47.917,4.6) -- (axis cs:44.828,4.6);
\draw[gray!55, line width=1.2pt] (axis cs:51.020,5.6) -- (axis cs:46.875,5.6);
\draw[gray!55, line width=1.2pt] (axis cs:52.727,6.6) -- (axis cs:38.462,6.6);
\draw[gray!55, line width=1.2pt] (axis cs:38.889,7.6) -- (axis cs:58.824,7.6);
\draw[gray!55, line width=1.2pt] (axis cs:41.509,8.6) -- (axis cs:40.741,8.6);
\draw[gray!55, line width=1.2pt] (axis cs:31.111,9.6) -- (axis cs:36.000,9.6);
\draw[gray!55, line width=1.2pt] (axis cs:54.167,10.6) -- (axis cs:32.258,10.6);
\draw[gray!55, line width=1.2pt] (axis cs:48.936,11.6) -- (axis cs:45.000,11.6);
\draw[gray!55, line width=1.2pt] (axis cs:50.000,12.6) -- (axis cs:37.500,12.6);
\draw[gray!55, line width=1.2pt] (axis cs:44.901,14.3) -- (axis cs:44.135,14.3);
\addplot[only marks, mark=*, mark size=2.0pt, tealblue] coordinates {(65.385,1) (34.783,2.6) (42.857,3.6) (47.917,4.6) (51.020,5.6) (52.727,6.6) (38.889,7.6) (41.509,8.6) (31.111,9.6) (54.167,10.6) (48.936,11.6) (50.000,12.6) (44.901,14.3)};
\addplot[only marks, mark=triangle*, mark size=2.6pt, burnt] coordinates {(20.000,1) (50.000,2.6) (55.000,3.6) (44.828,4.6) (46.875,5.6) (38.462,6.6) (58.824,7.6) (40.741,8.6) (36.000,9.6) (32.258,10.6) (45.000,11.6) (37.500,12.6) (44.135,14.3)};
\addplot[only marks, mark=|, mark size=3.4pt, black, line width=.9pt] coordinates {(46.226,1) (44.485,2.6) (46.534,3.6) (42.538,4.6) (44.207,5.6) (42.183,6.6) (42.770,7.6) (45.417,8.6) (43.019,9.6) (43.694,10.6) (44.788,11.6) (45.520,12.6) (44.105,14.3)};
\end{groupplot}
\end{tikzpicture}
\caption{Risk and recovery in twelve pairs. All values are in percent. Panels (a) and (b) show the two forms of the temporary loss. Both are larger under stress in every pair except biotechnology. In panel (c) the differences go in both directions, and on average the gaps of the test pairs closed about as often as random movements would.}\label{fig:pairs}
\end{figure}

The loss within 20 days was larger under stress in ten of the eleven test pairs (Figure~\ref{fig:pairs}). The exception is biotechnology, where the losses in the two states are approximately equal. The evidence depends on a small number of positions. Of the 820 positions with a known outcome, only 28, or 3.4\%, lost more after their gap had closed. When these later losses are excluded, the difference declines from 0.40 to 0.30 points and is no longer significant. The change comes from eleven positions opened under stress, which lost another 3.0 points on average. The four financial pairs do not determine the result. With the same weight for each of the six sectors, the differences are 0.47 points ($p=0.04$) and 0.32 points ($p=0.15$). Over 40 trading days, a horizon that was added later, they are 0.66 points ($p=0.01$) and 0.48 points ($p=0.06$).

The closing rate was lower under stress in seven pairs and higher in four. Each pair has only 17 to 33 stressed opportunities, and no single test pair shows a significant difference. Horizons of 20 and 60 trading days show no significant difference either ($p=0.69$ and $p=0.21$). Random movements would close 44\% of the gaps, which is also the actual rate of all opportunities. A selection of pairs whose gap was stable over the two preceding years did not raise the closing rate, which was 45\% compared with 44\% by chance (Appendix~B.5).

\subsection{Exit rules, artificial gaps and closer pairs}
\begin{figure}[!htb]\centering
\begin{tikzpicture}
\begin{groupplot}[group style={group size=2 by 1, horizontal sep=0.95cm}, paper, ymajorgrids=false, xmajorgrids, width=4.4cm, height=3.0cm, ymin=0.4, ymax=6.6, y dir=reverse, ytick={1,...,6}, title style={font=\scriptsize\bfseries}]
\nextgroupplot[title={(a) Profitable trades (\%)}, xmin=40, xmax=80, xtick={40,50,60,70,80}, yticklabels={{Original average, up to 250 days},{One quarter of the distance, up to 250 days},{\textbf{Moving average (rule of this paper)}},{Original average, up to 60 days},{Equal movement in either direction},{Fixed period of 20 days}}]
\draw[gray!55, line width=1.2pt] (axis cs:75.67,1) -- (axis cs:75.34,1);
\draw[gray!55, line width=1.2pt] (axis cs:69.02,2) -- (axis cs:69.23,2);
\draw[gray!55, line width=1.2pt] (axis cs:63.91,3) -- (axis cs:63.35,3);
\draw[gray!55, line width=1.2pt] (axis cs:61.39,4) -- (axis cs:59.26,4);
\draw[gray!55, line width=1.2pt] (axis cs:50.78,5) -- (axis cs:49.20,5);
\draw[gray!55, line width=1.2pt] (axis cs:46.90,6) -- (axis cs:45.29,6);
\addplot[only marks, mark=*, mark size=2.2pt, tealblue] coordinates {(75.67,1) (69.02,2) (63.91,3) (61.39,4) (50.78,5) (46.90,6)};
\addplot[only marks, mark=|, mark size=3.8pt, black, line width=1pt] coordinates {(75.34,1) (69.23,2) (63.35,3) (59.26,4) (49.20,5) (45.29,6)};
\nextgroupplot[title={(b) Average recovery (\%)}, xmin=-30, xmax=30, xtick={-30,-15,0,15,30}, yticklabels={}, legend style={at={(-0.10,-0.20)}, anchor=north, legend columns=3, /tikz/every even column/.append style={column sep=8pt}}]
\draw[tealblue!70, line width=1.1pt] (axis cs:-24.57,1) -- (axis cs:22.68,1);
\draw[tealblue!70, line width=1.1pt] (axis cs:-10.07,2) -- (axis cs:9.09,2);
\draw[tealblue!70, line width=1.1pt] (axis cs:-5.76,3) -- (axis cs:8.98,3);
\draw[tealblue!70, line width=1.1pt] (axis cs:-5.45,4) -- (axis cs:12.64,4);
\draw[tealblue!70, line width=1.1pt] (axis cs:-5.31,5) -- (axis cs:8.98,5);
\draw[tealblue!70, line width=1.1pt] (axis cs:-6.43,6) -- (axis cs:5.81,6);
\addplot[only marks, mark=*, mark size=2.2pt, tealblue] coordinates {(0.34,1) (-0.30,2) (2.47,3) (4.39,4) (2.27,5) (0.09,6)}; \addlegendentry{\hspace{1pt}Actual trades}
\addplot[only marks, mark=|, mark size=3.8pt, black, line width=1pt] coordinates {(-0.44,1) (-0.30,2) (0.79,3) (-1.07,4) (-0.78,5) (-0.57,6)}; \addlegendentry{\hspace{3pt}Random movements}
\addlegendimage{no marks, tealblue!70, line width=1.1pt} \addlegendentry{\hspace{1pt}95\% interval}
\end{groupplot}
\end{tikzpicture}
\caption{Six exit rules with the same entry rule, average of the test pairs. A trade ends when prices have covered the stated part of the original distance, or after the stated number of trading days. The rule with an equal movement ends a trade when the gap has returned or has moved the same distance further away. Positions that began too late for the limit of a rule are left out. Profits are measured after costs. The exit rule determines the share of profitable trades, and no rule shows a significant recovery.}\label{fig:rules}
\end{figure}
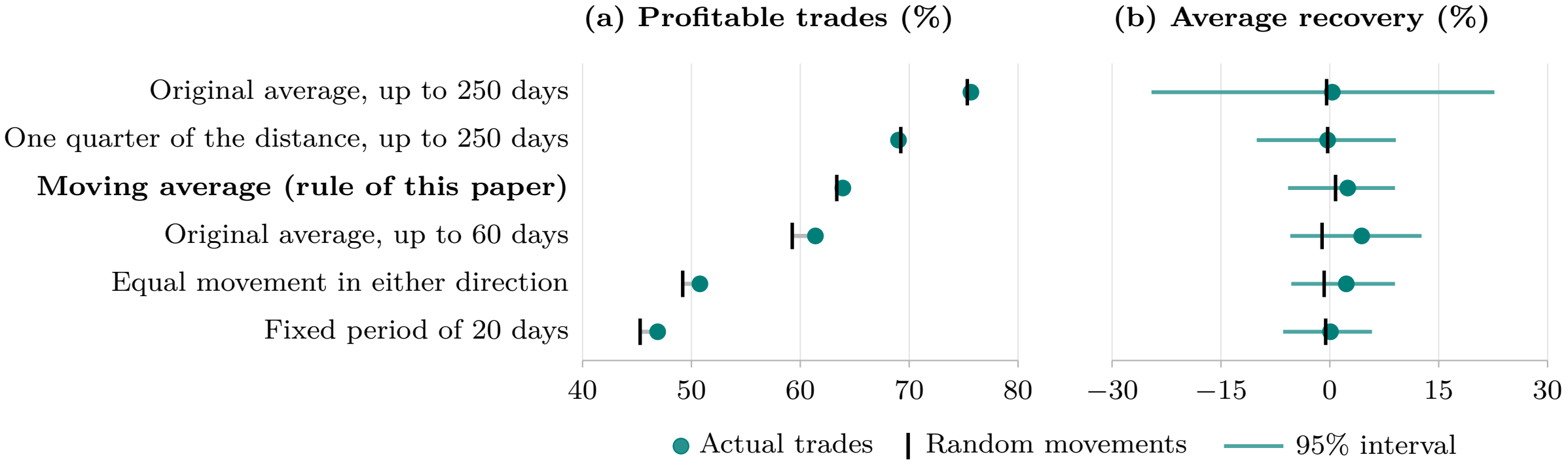

Figure~\ref{fig:rules} combines the entry rule of this paper with six exit rules. The moving-average rule has no time limit, and seven positions were still open at the end of the sample. When these positions and all random movements without an exit signal are valued on the last day, the average recovery is 1.5\% for the actual positions and zero for random movements.

Table~\ref{tab:scale} applies the strategy to artificial gaps that return to their level at a known speed. The half-life is the time in which such a gap covers half of its distance. The share of early exits is a poor measure of recovery, because it remains at 75\% even for a half-life of 20 trading days. The average recovery is far more informative. The original pair illustrates the limits of a short record. Its 71 trades show an average recovery of 29\%, close to the value for a half-life of 60 days, but its range of chance extends to 38\%. The interval from $-20$\% to 57\% also includes zero.

\begin{table}[!htb]\centering\footnotesize
\caption{The exits of the strategy, of random movements and of gaps that return at a known speed}\label{tab:scale}
\setlength{\tabcolsep}{5.2pt}
\begin{tabular}{@{}lrrrrrrr@{}}\toprule
 & Test & Random & \multicolumn{5}{c}{Artificial gaps that return, by half-life}\\\cmidrule(l){4-8}
 & pairs & movements & 120 days & 60 days & 40 days & 20 days & 10 days\\\midrule
\textbf{Average recovery (\%)} & \textbf{2} & \textbf{1} & \textbf{18} & \textbf{32} & \textbf{43} & \textbf{63} & \textbf{85}\\
Exit before the gap has returned (\%) & 81 & 81 & 82 & 81 & 80 & 75 & 65\\
Gap wider than on the signal day (\%) & 32 & 33 & 30 & 26 & 21 & 12 & 2\\
Profitable trades before costs (\%) & 68 & 67 & 70 & 74 & 78 & 87 & 95\\
Profitable trades after costs (\%) & 64 & 63 & & & & & \\
Open for more than 60 days (\%) & 19 & 19 & 15 & 11 & 8 & 3 & $<$1\\
Trading days to the exit signal & 38 & 38 & 35 & 32 & 29 & 24 & 18\\
\midrule Closed trades needed & & & 415 & 105 & 55 & 20 & 10\\\bottomrule
\end{tabular}
\note{The first column is the average of the eleven test pairs, with 816 positions. The 95\% interval of its average recovery extends from $-6$\% to 9\%. The second column keeps the size of the actual movements and draws their direction at random 2,000 times for each position. The other columns are illustrations. They apply the same rule to 600,000 days of an artificial gap, whose costs are not defined. The last row is the number of closed trades with which the average recovery can be distinguished from that of random movements in at least 80\% of the cases, at the 5\% level. It assumes independent trades and constant volatility, and actual records require somewhat more trades.}
\end{table}

\begin{figure}[!htb]\centering
\begin{tikzpicture}
\begin{groupplot}[group style={group size=2 by 1, horizontal sep=1.35cm}, paper, width=6.9cm, height=4.3cm, xmode=log, xmin=0.045, xmax=4.2, xtick={0.05,0.1,0.2,0.5,1,2}, xticklabels={0.05,0.1,0.2,0.5,1,2}, xminorticks=false, title style={font=\scriptsize\bfseries}, xlabel={Average distance on the signal day (\%)}, clip=false]
\nextgroupplot[title={(a) Average recovery (\%)}, ymin=-40, ymax=135, ytick={-25,0,25,50,75,100,125}]
\draw[gray!80, densely dashed, line width=.7pt] (axis cs:0.2,-40) -- (axis cs:0.2,135); \draw[gray!60, line width=.5pt] (axis cs:0.045,0) -- (axis cs:4.2,0);
\addplot[only marks, mark=square*, mark size=2.3pt, navy] coordinates {(0.0657,107.83) (0.1242,104.38) (0.0626,120.27)};
\addplot[only marks, mark=diamond*, mark size=3.1pt, burnt] coordinates {(0.2955,81.91) (0.6351,5.46) (0.5072,54.99) (0.2347,30.30) (0.4712,15.87) (0.5719,20.83)};
\addplot[only marks, mark=*, mark size=2.0pt, tealblue] coordinates {(2.2567,-18.20) (2.5370,-25.07) (1.6188,12.24) (1.9696,-1.02) (1.5685,31.42) (1.5709,1.86) (2.6010,15.91) (1.8602,2.46) (2.3346,18.73) (2.2255,-8.25) (1.8296,-2.90)};
\node[font=\scriptsize\bfseries, text=navy, anchor=center, inner sep=2pt] at (axis cs:0.085,90) {111\%};
\node[font=\scriptsize\bfseries, text=burnt!90!black, anchor=west, inner sep=2pt] at (axis cs:0.62,62) {35\%};
\node[font=\scriptsize\bfseries, text=tealblue, anchor=west, inner sep=2pt] at (axis cs:3.0,3) {2\%};
\node[font=\scriptsize, anchor=north west, align=left, inner sep=1.5pt, fill=white] at (axis cs:0.0475,-5) {cost of opening\\and closing};
\nextgroupplot[title={(b) Profitable trades after costs (\%)}, ymin=0, ymax=85, ytick={0,20,40,60,80}, legend style={at={(-0.12,-0.34)}, anchor=north, legend columns=3, /tikz/every even column/.append style={column sep=8pt}}]
\draw[gray!80, densely dashed, line width=.7pt] (axis cs:0.2,0) -- (axis cs:0.2,85);
\addplot[only marks, mark=square*, mark size=2.3pt, navy] coordinates {(0.0657,2.67) (0.1242,7.93) (0.0626,1.00)}; \addlegendentry{\hspace{1pt}Same assets}
\addplot[only marks, mark=diamond*, mark size=3.1pt, burnt] coordinates {(0.2955,19.00) (0.6351,44.74) (0.5072,48.31) (0.2347,12.79) (0.4712,44.74) (0.5719,48.10)}; \addlegendentry{\hspace{1pt}Same sector, two indexes}
\addplot[only marks, mark=*, mark size=2.0pt, tealblue] coordinates {(2.2567,64.29) (2.5370,64.71) (1.6188,69.74) (1.9696,66.67) (1.5685,71.60) (1.5709,52.86) (2.6010,67.50) (1.8602,57.14) (2.3346,63.29) (2.2255,65.67) (1.8296,63.51)}; \addlegendentry{\hspace{1pt}Sector and industry}
\node[font=\scriptsize\bfseries, text=navy, anchor=center, inner sep=2pt] at (axis cs:0.085,14) {4\%};
\node[font=\scriptsize\bfseries, text=burnt!90!black, anchor=east, inner sep=2pt] at (axis cs:0.36,41) {36\%};
\node[font=\scriptsize\bfseries, text=tealblue, anchor=east, inner sep=2pt] at (axis cs:1.25,62) {64\%};
\end{groupplot}
\end{tikzpicture}
\caption{Recovery and profit in twenty pairs. Each symbol is one pair, and the percentages in color are the averages of the three groups. The dashed line marks the cost of opening and closing a position, 0.2\% of the amount invested. The recovery falls as the gaps become larger, and the share of profitable trades rises.}\label{fig:related}
\end{figure}
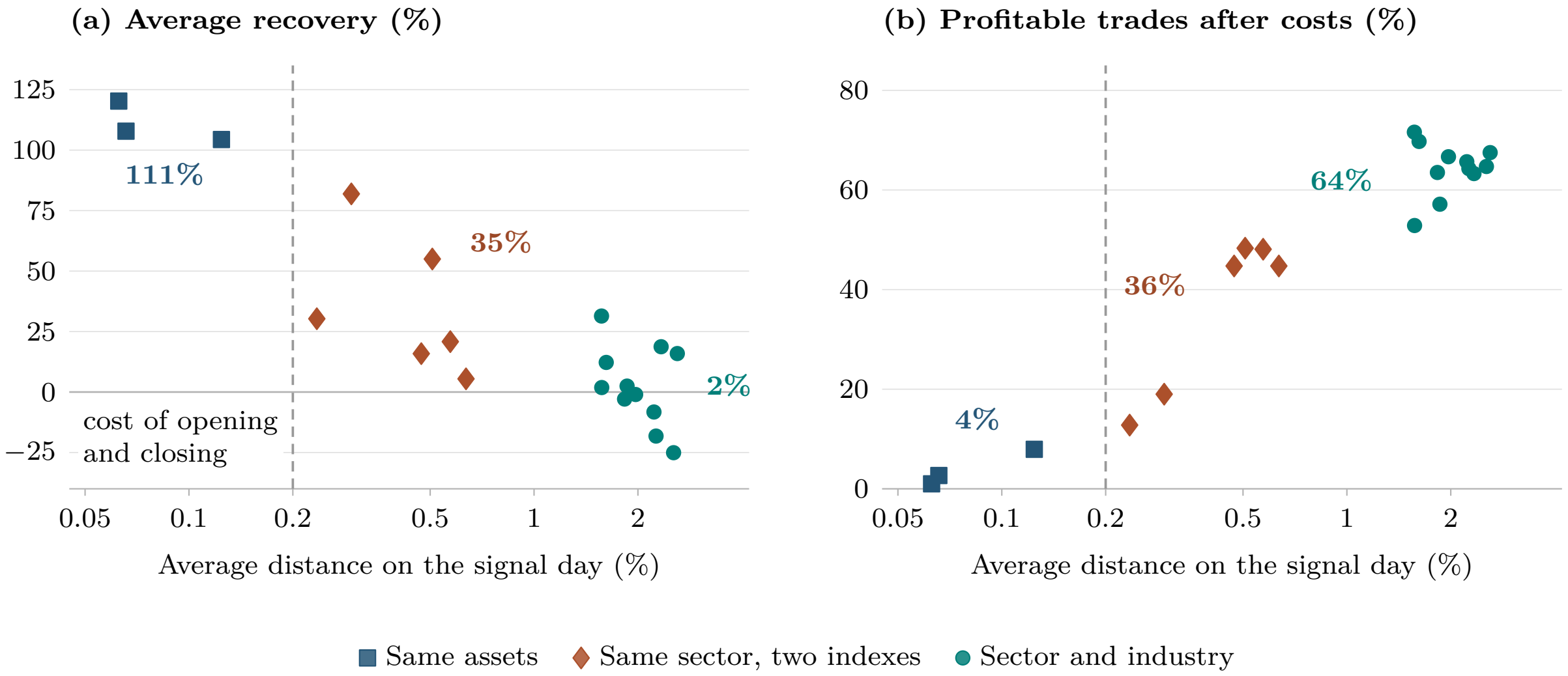

Figure~\ref{fig:related} compares the test pairs with the nine equity and gold pairs of Section~\ref{sec:related}, in which one fund comes from State Street and the other from iShares. The average recovery rises with the closeness of the relationship, from 2\% for a sector and one of its industries to 35\% for two funds of the same sector (interval 17\% to 50\%) and 111\% for two funds with the same assets (88\% to 127\%). A value above 100\% means that the gaps passed their original average. The share of profitable trades leads to the opposite ranking. After costs 4\% of the trades between funds with the same assets earned a profit, compared with 36\% in the second group and 64\% in the test pairs.

The result of a trade is closely related to its length. Of the test-pair positions, 662 had an exit signal within 60 trading days, and 79\% of them earned a profit after costs. The other 154 were open for longer, and only five of them did. After 60 trading days the moving average contains only prices from the time after the signal, so a gap that meets it has usually moved to a new level. A limit on the holding period would not have improved the result, because these positions had already lost 4.3\% on average on day 60 and their average result did not change afterwards.

\subsection{Size and direction of the movements under stress}\label{sec:scale}
Larger losses together with similar closing rates help to distinguish among the three effects of Section~\ref{sec:mechanism}. Forced sales imply more frequent recovery under stress, and a change in relative value implies less frequent recovery. On average the test pairs show neither, and their results are consistent with a change of scale. Under stress the daily volatility of the gap was 34\% higher, its distance from the average was 26\% greater and the loss within 20 days was 32\% larger. In units of the gap's own daily movement the distance was similar, with 4.7 in calm conditions and 4.5 under stress. When each loss is divided by the volatility of the gap at entry, the averages of the two states are almost equal ($p=0.61$).

Part of this pattern follows from the entry rule, because a more volatile gap must be farther away before a position is opened. Appendix~B.5.5 repeats the comparison for all trading days, regardless of the size of the gap. The additional loss under stress was 0.42 points on all trading days and 0.40 points after an unusual gap. Larger losses appear to be a general property of volatile markets and are not specific to the days on which a pairs trade begins.

The evidence on direction is weaker. In the 40 days after a stressed day the gaps moved away from their average by 0.16\%, and after a calm day they moved toward it by 0.09\%. Chance alone would rarely produce a difference of 0.26 points ($p=0.02$), but it is small compared with typical movements of about 3\%, and it appears in only seven pairs. When other software estimates the stress states, the difference declines to 0.18 points and is no longer significant ($p=0.12$).

\subsection{Forecasts of temporary losses}
Each January the forecasting equations are estimated on all earlier years and applied to the following year, beginning in 2012. Recent volatility is informative (Table~\ref{tab:info}). On all trading days it reduces the squared error by 7.5\% for the temporary loss and by 44\% for the future volatility of the gap. The stress probabilities alone do not improve on the historical average. When they are added to recent volatility, the error for the temporary loss rises by 3.4\% on average.

\begin{table}[!htb]\centering\footnotesize
\caption{Squared forecast error of three forecasts, relative to the historical average (= 100)}\label{tab:info}
\setlength{\tabcolsep}{8pt}
\begin{tabular}{@{}lrrrrr@{}}\toprule
 & Historical & Stress & Recent & & Effect of adding\\
Quantity to be forecast & average & probabilities & volatility & Both & stress (\%)\\\midrule
\multicolumn{6}{@{}l}{\emph{Temporary loss within 20 days, all trading days}}\\
\quad Original pair (XLE--XOP) & 100 & 103.2 & 92.5 & 94.6 & +2.2\\
\quad Average of the test pairs & 100 & 102.9 & 92.5 & 95.5 & +3.4\\
\multicolumn{6}{@{}l}{\emph{Temporary loss within 20 days, signal days only}}\\
\quad Original pair (XLE--XOP) & 100 & 87.6 & 88.3 & 85.1 & $-3.6$\\
\quad Average of the test pairs & 100 & 106.5 & 91.1 & 95.6 & +5.0\\
\multicolumn{6}{@{}l}{\emph{Volatility of the gap over the next 20 days, all trading days}}\\
\quad Original pair (XLE--XOP) & 100 & 96.1 & 63.2 & 64.5 & +2.1\\
\quad Average of the test pairs & 100 & 102.7 & 56.0 & 58.8 & +5.2\\
\bottomrule
\end{tabular}
\note{A lower value indicates a better forecast. The last column is the change of the error when the two stress probabilities are added to recent volatility. Each forecast refers to a position opened in the direction of the strategy. The forecasts cover 2012--2026 and use equations estimated on all earlier years. The comparison on signal days was added after the other results were known.}
\end{table}

A decision to trade arises only when the gap is unusual, and the comparison on signal days was added for this reason. In the original pair the stress model reduced the error by 3.6\%. In the test pairs it raised the error by 5.0\% on average, and in ten of the eleven pairs. The size of the increase is uncertain. Three financial pairs raise the average, and without the four financial pairs the error increases by 1.3\%. The model has only two states, while volatility changes continuously, and it defines them in relation to the two years on which it was estimated. For the financial sector, the daily standard deviation of the volatile state was 1.1\% for the trading year 2015 and 6.2\% for 2010. The same probability of stress can describe very different levels of risk.

\subsection{Strategies with and without stress signals}
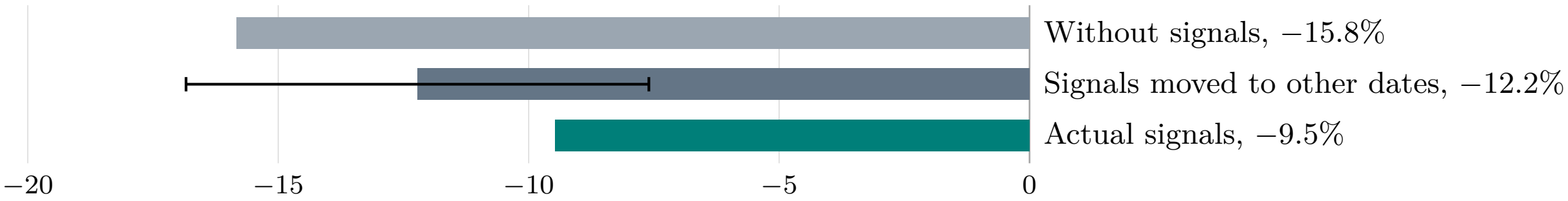
\begin{figure}[!htb]\centering
\begin{tikzpicture}[x=0.52cm,y=0.53cm,font=\footnotesize]
\draw[gray!30, line width=.3pt] (-20,0.55) -- (-20,-2.55); \node[anchor=north, font=\scriptsize] at (-20,-2.55) {$-20$};
\draw[gray!30, line width=.3pt] (-15,0.55) -- (-15,-2.55); \node[anchor=north, font=\scriptsize] at (-15,-2.55) {$-15$};
\draw[gray!30, line width=.3pt] (-10,0.55) -- (-10,-2.55); \node[anchor=north, font=\scriptsize] at (-10,-2.55) {$-10$};
\draw[gray!30, line width=.3pt] (-5,0.55) -- (-5,-2.55); \node[anchor=north, font=\scriptsize] at (-5,-2.55) {$-5$};
\draw[gray!70, line width=.5pt] (0,0.55) -- (0,-2.55); \node[anchor=north, font=\scriptsize] at (0,-2.55) {0};
\fill[slate!55] (-15.83,-0.31) rectangle (0,0.31); \node[anchor=west, inner sep=4pt] at (0,0) {Without signals, $-15.8$\%};
\fill[slate!85] (-12.22,-1.31) rectangle (0,-0.69); \node[anchor=west, inner sep=4pt] at (0,-1) {Signals moved to other dates, $-12.2$\%};
\fill[tealblue] (-9.47,-2.31) rectangle (0,-1.69); \node[anchor=west, inner sep=4pt] at (0,-2) {Actual signals, $-9.5$\%};
\draw[black, line width=.8pt] (-16.84,-1) -- (-7.60,-1); \draw[black, line width=.8pt] (-16.84,-1.14) -- (-16.84,-0.86); \draw[black, line width=.8pt] (-7.60,-1.14) -- (-7.60,-0.86);
\end{tikzpicture}
\caption{Average total return of the eleven test pairs, July 2008 to December 2026 (\%). The middle bar is the average of 182 versions in which the calendars of the two signals are moved to other dates, and the line contains 90\% of these versions. They keep 57\% of the improvement on average, and 15\% of them performed at least as well as the actual signals.}\label{fig:moved}
\end{figure}

Table~\ref{tab:risk} compares the strategies of the original pair, of the average test pair and of the portfolio. Without signals the strategy incurred a loss in eight of the eleven test pairs. With them, four test pairs had a positive total return (Table~B35). When the same signals are moved to other dates, trading is restricted to a similar extent, and more than half of the improvement in the average return remains (Figure~\ref{fig:moved}). With realistic costs, an account of \$10 million in the original pair would have earned 0.2 percentage point a year more than Treasury bills (Appendix~B.12).

\begin{table}[!htb]\centering\footnotesize
\caption{Return and risk of the strategies after costs, July 2008 to December 2026}\label{tab:risk}
\setlength{\tabcolsep}{7pt}
\begin{tabular}{@{}lrrrrrr@{}}\toprule
 & \multicolumn{2}{c}{Original pair} & \multicolumn{2}{c}{Average test pair} & \multicolumn{2}{c}{Portfolio}\\\cmidrule(lr){2-3}\cmidrule(lr){4-5}\cmidrule(l){6-7}
Stress signals & without & with & without & with & without & with\\\midrule
Return a year (\%) & 0.7 & 1.4 & $-1.1$ & $-0.6$ & $-0.9$ & $-0.5$\\
Volatility a year (\%) & 4.9 & 3.2 & 6.6 & 5.1 & 2.5 & 2.0\\
Sharpe ratio & 0.16 & 0.45 & $-0.12$ & $-0.09$ & $-0.35$ & $-0.25$\\
Maximum drawdown (\%) & 11.6 & 6.5 & 33.3 & 25.2 & 18.4 & 12.1\\
Worst calendar year (\%) & $-8.1$ & $-3.8$ & $-11.5$ & $-8.2$ & $-3.5$ & $-2.8$\\
Trades a year & 4.2 & 3.4 & 4.3 & 3.4 & 47.3 & 37.2\\
Trading days in a trade & 30 & 27 & 34 & 34 & 33 & 34\\
Days with a position (\%) & 50 & 36 & 57 & 45 & 99 & 94\\
Profitable trades (\%) & 71 & 76 & 61 & 60 & 62 & 60\\\bottomrule
\end{tabular}
\note{The maximum drawdown is the largest decline from a previous peak. The portfolio divides its capital equally among the eleven test pairs. Cash earns no interest. These strategies close all positions at the end of the year, and their figures for single trades can differ from those of Section~\ref{sec:exit}.}
\end{table}

\subsection{A pre-trade report}
Table~\ref{tab:report} contains the record of all 823 opportunities of the test pairs, and a manager can place the record of another pair beside it. Section~\ref{sec:losses} discusses the difference between the two states of the sector.

\begin{table}[!htb]\centering\footnotesize
\caption{A pre-trade report: the record of the eleven test pairs}\label{tab:report}
\setlength{\tabcolsep}{12pt}
\begin{tabular}{@{}lrr@{}}\toprule
 & Calm sector & Stressed sector\\\midrule
\multicolumn{3}{@{}l}{\emph{Size of the record}}\\
\quad Earlier opportunities & 547 & 276\\
\multicolumn{3}{@{}l}{\emph{Largest loss of a position that is held for 40 trading days}}\\
\quad Average / worst tenth (\%) & 1.8 / 4.2 & 2.5 / 6.4\\
\quad Probability of a loss of more than 2\% (\%) & 34 & 42\\
\multicolumn{3}{@{}l}{\emph{Share of gaps that return to their original average}}\\
\quad Within 20 / 40 / 60 days (\%) & 29 / 45 / 56 & 31 / 43 / 50\\
\multicolumn{3}{@{}l}{\emph{Contribution of prices to the closing of the trade}}\\
\quad Average recovery at the exit signal (\%) & 7 & $-5$\\
\multicolumn{3}{@{}l}{\emph{Result at the actual exit, after costs}}\\
\quad Share of profitable positions (\%) & 64 & 64\\
\quad Average result (\%) & $-0.09$ & $-0.54$\\
\quad Share with a loss of more than 2\% (\%) & 14 & 21\\
\bottomrule
\end{tabular}
\note{The table counts all opportunities of the test pairs together, so its values can differ slightly from the averages of the pairs in the text. The losses in the second block refer to a hypothetical holding period of 40 trading days, even if the exit signal occurred earlier. The accompanying tools add the current score and the recent volatility of the gap, the stability of the hedge, the break-even cost and the comparison with random movements.}
\end{table}

\subsection{Technical terms}\label{app:words}
Table~\ref{tab:terms} explains the technical terms of the main text in plain language.

\begin{table}[!htb]\centering\footnotesize
\caption{Technical terms of the main text}\label{tab:terms}
\renewcommand{\arraystretch}{0.98}
\begin{tabular}{@{}l>{\raggedright\arraybackslash}p{12.95cm}@{}}\toprule
Term & Explanation\\\midrule
Gap & The difference between the prices of the two assets of a pair, adjusted for their usual relationship. It is stated in percent of the amount invested.\\
Hedge & The division of the investment between the two assets that offsets their common movements.\\
Moving average & The average of the gap over the previous 60 trading days. It is calculated again every day.\\
Original average & The moving average on the signal day. It does not change afterwards.\\
Score & The distance of the gap from its moving average in standard deviations. The standard deviation describes the typical size of the variation.\\
Signal, exit signal & The day on which the score passes 2 or $-2$, and the later day on which it returns to zero.\\
Mean reversion & The tendency of a price gap to return to its usual level.\\
Recovery ratio & The share of the original gap that prices have covered at the exit signal. A value of 100\% is a complete recovery, and a negative value means that the gap has become wider.\\
Observed recovery & The recovery between the signal and the exit signal.\\
Captured recovery & The part that a position receives if it is opened and closed one trading day after the signals.\\
Random movements & Simulated movements of the same size as the actual ones, whose direction is decided by chance. They show the result of a rule if prices have no tendency to return.\\
Range of chance & The range that contains the average recovery of random movements in 95\% of the cases. A recovery above this range is called \emph{beyond chance}.\\
Broad pair, close pair & A broad fund and one of its parts, and two funds for the same market segment.\\
Basis point & One hundredth of a percent. A cost of 10 basis points is \$1 for every \$1,000 traded.\\
Break-even cost & The trading cost at which the average trade earns neither a profit nor a loss.\\
Temporary loss & The decline of a position from its value at entry to its lowest value within a stated period.\\
Volatility & The standard deviation of daily changes, a measure of how strongly prices or gaps fluctuate.\\
Market stress & A state of high volatility. A statistical model estimates its probability for every day.\\
Sharpe ratio & The average return divided by its volatility, a measure of return per unit of risk.\\
Maximum drawdown & The largest decline of an account from a previous peak.\\
95\% interval & A range that describes the precision of an estimate. If it includes zero, the estimate does not differ reliably from zero.\\
$p$-value & The probability of a difference at least as large if only chance were at work. Values below 0.05 are usually regarded as evidence of a difference.\\
\bottomrule
\end{tabular}
\end{table}
\end{document}